\PassOptionsToPackage{unicode}{hyperref}
\PassOptionsToPackage{hyphens}{url}
\PassOptionsToPackage{dvipsnames,svgnames,x11names}{xcolor}
\documentclass[
  11pt,
]{article}
\usepackage{xcolor}
\usepackage[margin=1in]{geometry}
\usepackage{amsmath,amssymb}
\usepackage{iftex}
\ifPDFTeX
  \usepackage[T1]{fontenc}
  \usepackage[utf8]{inputenc}
  \usepackage{textcomp} 
\else 
  \usepackage{unicode-math} 
  \defaultfontfeatures{Scale=MatchLowercase}
  \defaultfontfeatures[\rmfamily]{Ligatures=TeX,Scale=1}
\fi
\usepackage{lmodern}
\ifPDFTeX\else
\fi
\IfFileExists{upquote.sty}{\usepackage{upquote}}{}
\IfFileExists{microtype.sty}{
  \usepackage[]{microtype}
  \UseMicrotypeSet[protrusion]{basicmath} 
}{}
\makeatletter
\@ifundefined{KOMAClassName}{
  \IfFileExists{parskip.sty}{%
    \usepackage{parskip}
  }{
    \setlength{\parindent}{0pt}
    \setlength{\parskip}{6pt plus 2pt minus 1pt}}
}{
  \KOMAoptions{parskip=half}}
\makeatother
\usepackage{longtable,booktabs,array}
\usepackage{caption}
\usepackage{calc} 
\usepackage{etoolbox}
\makeatletter
\patchcmd\longtable{\par}{\if@noskipsec\mbox{}\fi\par}{}{}
\makeatother
\IfFileExists{footnotehyper.sty}{\usepackage{footnotehyper}}{\usepackage{footnote}}
\makesavenoteenv{longtable}
\usepackage{graphicx}
\makeatletter
\newsavebox\pandoc@box
\newcommand*\pandocbounded[1]{
  \sbox\pandoc@box{#1}%
  \Gscale@div\@tempa{\textheight}{\dimexpr\ht\pandoc@box+\dp\pandoc@box\relax}%
  \Gscale@div\@tempb{\linewidth}{\wd\pandoc@box}%
  \ifdim\@tempb\p@<\@tempa\p@\let\@tempa\@tempb\fi
  \ifdim\@tempa\p@<\p@\scalebox{\@tempa}{\usebox\pandoc@box}%
  \else\usebox{\pandoc@box}%
  \fi%
}
\def\fps@figure{htbp}
\makeatother
\providecommand{\tightlist}{%
  \setlength{\itemsep}{0pt}\setlength{\parskip}{0pt}}
\usepackage[numbers]{natbib}
\usepackage{bookmark}
\IfFileExists{xurl.sty}{\usepackage{xurl}}{} 
\hypersetup{
  pdftitle={AI for 2D Materials: A Systematic Map and Readiness Assessment},
  pdfauthor={Mingguang Chen --- DeepGrounding --- deepgroundingai@gmail.com},
  colorlinks=true,
  linkcolor={Maroon},
  filecolor={Maroon},
  citecolor={Blue},
  urlcolor={Blue},
  pdfcreator={LaTeX via pandoc}}

\title{AI for 2D Materials: A Systematic Map and Readiness Assessment}
\author{Mingguang Chen\textsuperscript{1,$*$}\\[6pt]
{\small \textsuperscript{1}DeepGrounding}\\[2pt]
{\small \textsuperscript{$*$}Corresponding author. Email: \href{mailto:deepgroundingai@gmail.com}{deepgroundingai@gmail.com}}}
\date{10 September 2026}

\begin{document}
\maketitle
\begin{abstract}
Two-dimensional materials research has the preconditions for AI for
Science that most of materials science lacks -- curated databases of
thousands of monolayers, working machine-learned potentials, and a
computational culture -- which makes it a useful test of what AI
adoption actually looks like when the ground is prepared. We map the
field systematically. Because 2D materials has no home arXiv category,
the corpus is a frame built from five categories rather than one, so we
measure its recall (96.1\% against 380 papers from seven probes) as well
as its bleed. Every preprint filed under those categories between
September 2021 and September 2026 was harvested month by month, giving
99,167 records, of which 87\% are off-topic; a two-stage classifier
cascade reduces contamination of the on-topic set from 30\% to a
measured 14\%, leaving 14,494 records classified along two axes --
material family and mode of inquiry -- with per-class agreement reported
against hand labels. Three findings emerge. AI has entered 4.4\% of the
field, and adoption correlates with the cost of checking a prediction
rather than with data volume or scientific stakes. Excluding
material-agnostic methodology, which is where machine-learning method
papers land, adoption is 16.6\% in discovery and 6.8\% in ab initio,
where a calculation can check a claim, against 2.2\% in synthesis and
1.8\% in characterization, where checking needs an experiment; pooled
over the corpus as harvested the discovery figure is 34\%. These rates
carry the cascade's residual 14\% contamination, which we have not shown
to be uniform across cells, so they are reliable to a point or two and
their ordering rather than their decimals is the result. One application
has genuinely shipped -- computer vision on instrument data, 81 of its
97 papers in characterization -- and conventional taxonomies that fold
image analysis into generic regression would render it invisible. And
the field's infrastructure is asymmetric: every database it has built is
computational, none records what was made, and the fastest-growing mode
in the corpus is synthesis, at +33\% with almost no AI. Closed-loop
autonomous growth does now appear in this literature, but every instance
optimises a material the field already knows how to make; nothing in
five years closes a loop on a monolayer that has never been grown. We
conclude that the highest-value interventions are releasing labelled
characterization data, building a time-stamped benchmark of
experimentally realised 2D materials, and modelling synthesizability
rather than automating synthesis. Corpus, labels, validation sets and
scripts are released.
\end{abstract}

\section{Introduction}\label{introduction}

Two-dimensional materials are an unusually well-instrumented field with
an unusually computational culture. Twenty years after the isolation of
graphene \citep{Novoselov2004Electric}, the field has assembled
something most of materials science lacks: curated databases of
thousands of monolayers with computed properties
\citep{Haastrup2018Computational, Mounet2018Twodimensional, Zhou20192DMatPedia, Choudhary2020Joint},
machine-learned interatomic potentials that work
\citep{Batatia2022MACE, Deng2023CHGNet}, and a research community fluent
in high-throughput calculation. If artificial intelligence were going to
change how materials research is done, this is a field where the
preconditions are in place.

So it is worth asking what has actually happened, and the question turns
out to be harder to answer than to ask. Machine learning in 2D materials
is already reviewed
\citep{Ryu2022Understanding, Lu2024When, Bhowmik2022Chemical, He2023From},
and those reviews describe the best work well. What none of them can do
--- because a narrative review selects rather than enumerates --- is say
what \emph{fraction} of the field uses AI, which parts of it, and which
parts of it do not. A literature reads as more AI-saturated than it is
when the papers a review picks are the ones that use AI.

This survey answers that question by measurement. We harvest every arXiv
preprint filed under any of five categories between September 2021 and
September 2026 --- 99,167 records --- classify each on two axes, and
release the corpus, the labels, the hand-labelled validation sets and
the scripts.

Doing this required solving a problem the field's own structure creates.
Superconductivity has \texttt{cond-mat.supr-con}; 2D materials has no
home arXiv category. Graphene physics is filed under mesoscale physics,
MXene synthesis under materials science, twisted-bilayer correlations
under strongly correlated electrons, 2D photonics under optics. A survey
here cannot define its corpus as \emph{a category} and must build a
frame instead --- which means it owes the reader a \emph{recall}
measurement, not only the bleed rate a category-defined survey reports.
We measure recall at 96.1\% against 380 papers drawn from seven probes
of sub-literatures a 2D survey must not miss, and we report the price:
87\% of the resulting frame is off-topic, and clearing it takes a
two-stage classifier cascade whose residual contamination we measure
rather than assume.

Three findings emerge.

\emph{AI has entered 4.4\% of the field, and the variation is the
story.} Within real material families, adoption ranges from 1.1\% in
theory to 16.6\% in discovery. It correlates with the cost of checking a
prediction and with little else we can measure --- not data volume, not
scientific stakes, not the size of a literature. We report this as a
cross-sectional association, not a causal identification: disciplinary
culture, funding structure and journal preference are plausible
confounders that this design cannot separate. Characterization generates
more data than any other mode and carries 1.8\%; moiré systems carry the
period's most consequential physics and among the lowest adoption in the
corpus.

\emph{One application has genuinely shipped, and conventional taxonomies
hide it.} Computer vision on instrument data --- flake identification,
Raman classification, microscopy and diffraction analysis --- accounts
for 81 of its 97 corpus papers in characterization alone.
Condensed-matter AI taxonomies conventionally fold image analysis into
generic regression, which would scatter these papers among 232 others
and make the field's one working application statistically invisible. We
keep it separate for that reason.

\emph{The infrastructure is mature and asymmetric.} Every database this
field has built is computational: they enumerate structures and compute
ground-state properties. None records what was actually made --- no
growth temperature, no precursor, no yield, and above all no failures.
The consequence is visible in the counts: synthesis is the
fastest-growing mode in the corpus at +33\% and carries 2.2\% AI
adoption. Closed-loop autonomous growth does exist here --- and every
instance of it optimises a material the field already knows how to make.

We conclude that the highest-value interventions are not better models.
They are releasing the characterization data that already exists,
building a time-stamped benchmark of experimentally realised 2D
materials, and modelling synthesizability rather than automating
synthesis.

\section{Preliminaries and taxonomy}\label{preliminaries-and-taxonomy}

\section{Terms this field
overloads}\label{terms-this-field-overloads}

Four words in this field carry more than one meaning, and every one of
them cost us mislabelled papers before the definitions below were
written down.

\emph{``Two-dimensional''} is the worst offender, because it is a
statement about dimensionality at least as often as about a class of
material. A two-dimensional electron gas in a GaAs quantum well is 2D;
it is not a 2D material. Neither is a two-dimensional Hubbard, Lieb or
dice lattice model, a two-dimensional Fermi gas of cold atoms, a 2D
photonic crystal, or two-dimensional electronic spectroscopy --- a
technique whose two dimensions are frequency axes. Throughout this
survey, \emph{2D material} means an atomically thin crystal of a layered
or van der Waals compound, or a monolayer of a material that can be
prepared as one.

\emph{``Layered''} is not a synonym for it. Kagome metals, bulk
topological insulators, cuprates and layered organic conductors are all
layered; none belongs to the 2D-materials literature, and treating them
as members would silently import large neighbouring fields. We draw the
line at material identity: the canon of §2.2, in any sample form.

\emph{``Heterostructure''} covers two things that have opposite data
situations. A twisted bilayer, where the moiré superlattice is the
object of study, is a system whose physics lives in continuum models and
whose structures no database enumerates. An untwisted stack --- graphene
on hBN, a TMD on a substrate --- is an assembly problem whose difficulty
is transfer and interface cleanliness. This survey separates them:
\texttt{moire} is reserved for systems where the twist is the object,
and untwisted stacks are counted under their dominant constituent.

\emph{``AI''} is used in this literature for at least three unrelated
things: a method the authors used, a motivation they cite, and an
application their device is built to serve. Only the first counts here.
A paper on 2D spintronics \emph{for} neuromorphic computing builds
hardware to run neural networks; it does not use one, and it is tagged
\texttt{ai\_method\ =\ none}. Nor does ordinary numerics become AI by
being large: density functional theory, Monte Carlo, and least-squares
fitting are not machine learning, and neither is an evolutionary
structure search.

\begin{figure}
\centering
\pandocbounded{\includegraphics[keepaspectratio,alt={The taxonomy. Every on-topic record carries one material family, one mode of inquiry, and --- where it uses a machine-learning method in its own work --- one AI method. Counts are on-topic records; the AI lens applies to 643 of 14,494.}]{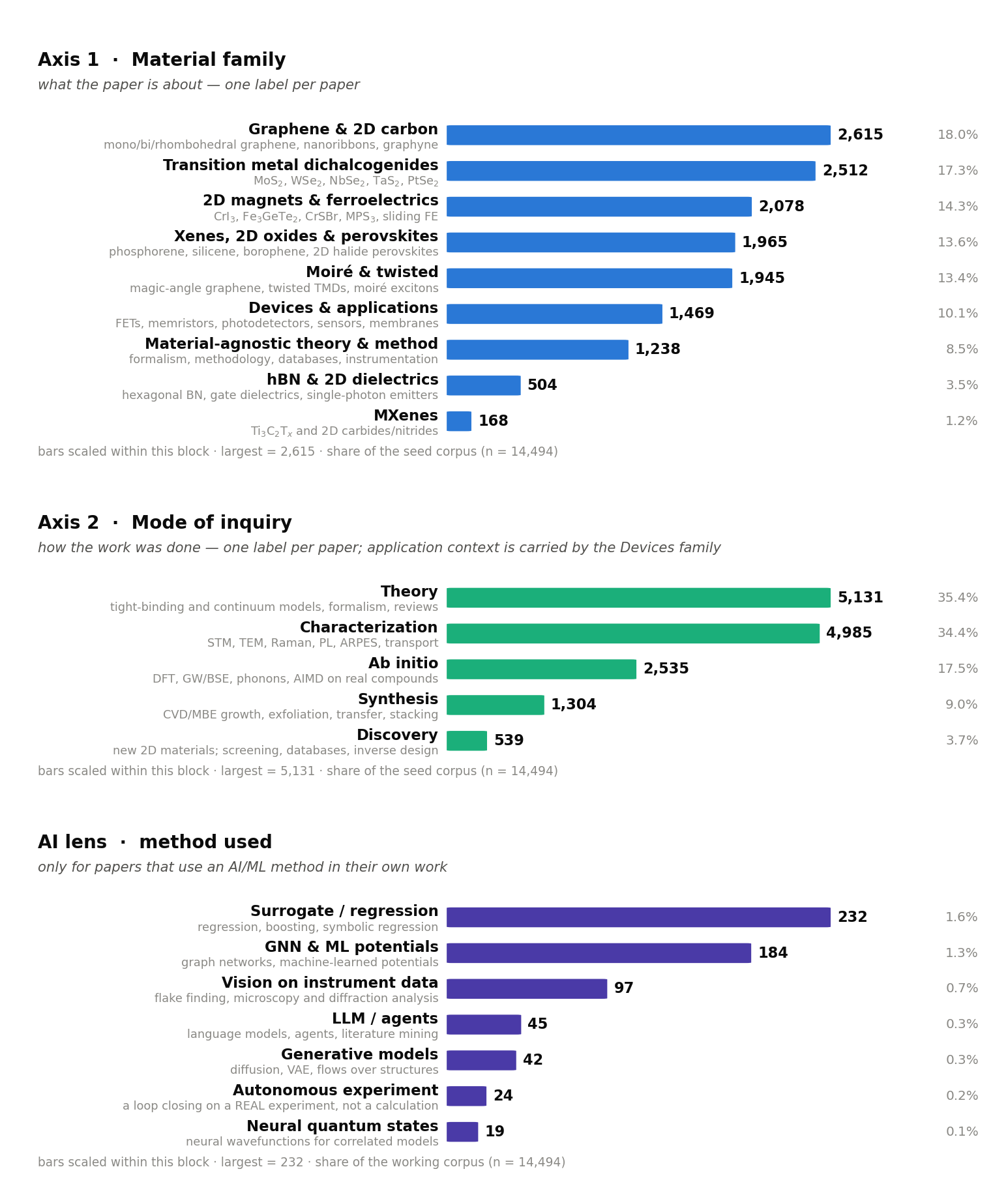}}
\caption{\emph{The taxonomy.} Every on-topic record carries one material
family, one mode of inquiry, and --- where it uses a machine-learning
method in its own work --- one AI method. Counts are on-topic records;
the AI lens applies to 643 of 14,494.}
\end{figure}

\section{The two axes}\label{the-two-axes}

Every on-topic record is placed on two axes, which answer different
questions and are deliberately independent: \emph{what is being studied}
and \emph{how the work was done}.

\emph{Axis 1, family --- the research object.} Nine values:
\texttt{graphene} (graphene and 2D graphenic carbon), \texttt{tmd}
(transition metal dichalcogenides), \texttt{hbn\_diel} (hBN and 2D
dielectrics), \texttt{mxene} (MXenes and 2D carbides/nitrides),
\texttt{magnetic} (2D magnets, ferroelectrics and multiferroics),
\texttt{moire} (twisted superlattices), \texttt{other\_2d} (elemental
monolayers, 2D oxides, 2D halide perovskites, 2D polymers),
\texttt{device} (a device or architecture is itself the object), and
\texttt{general} (material-agnostic work).

Papers span families, so the axis carries a priority order:
\texttt{device} \textgreater{} \texttt{moire} \textgreater{} specific
material family \textgreater{} \texttt{other\_2d} \textgreater{}
\texttt{general}. A twisted-bilayer-graphene transistor is a device
paper; twisted bilayer graphene physics is \texttt{moire}; monolayer
graphene physics is \texttt{graphene}. The axis records the research
\emph{object}, not the motivation: a first-principles study of a
monolayer's catalytic activity is a paper about that material, not about
a device, however explicitly the abstract names the application. Getting
this wrong turns \texttt{device} into a tag for what authors say their
work is for, which is precisely the conflation the two-axis design
exists to prevent. Putting \texttt{device} first is a choice, and we
checked it does not swallow the axis: device papers are 1,469 of 14,494
on-topic records, 10.1\%, far below the level at which the family axis
would collapse into ``was there a device''. (A pre-labelling keyword
probe put this at 4.7\%; the measured figure is higher because keyword
matching missed device papers whose abstracts name a figure of merit
rather than a device type. The conclusion is unchanged and the measured
number is the one to use.)

The nine values were sized before being frozen. An earlier draft carried
eleven; two were merged into \texttt{other\_2d} after a counting probe
showed they could not populate a row once assignment became exclusive,
and \texttt{moire} was narrowed from a combined
moiré-and-heterostructure value for the reason given in §2.1.

\emph{Axis 2, mode of inquiry.} Five values, describing how the work was
done and never whether the topic is applied --- application context is
carried by \texttt{family\ =\ device}, so a transistor paper still gets
theory, synthesis or characterization like any other: \texttt{theory}
(analytical and model-based work, including reviews and paper designs),
\texttt{abinitio} (first-principles calculation on real compounds),
\texttt{discovery} (reporting a new 2D material, or searching a
candidate space), \texttt{synthesis} (making the material or device is
the advance), and \texttt{characterization} (measuring existing samples,
and analysing such measurements).

\emph{The AI lens.} Records that use a machine-learning method in their
own work carry \texttt{ai\_method}: \texttt{surrogate},
\texttt{gnn\_potential}, \texttt{generative}, \texttt{vision},
\texttt{llm}, \texttt{nqs}, \texttt{autonomous\_exp}, or \texttt{none}.

Two of these deserve comment because they depart from how
condensed-matter AI is usually carved up. \texttt{vision} --- computer
vision on instrument data: flake identification, microscopy and
diffraction analysis --- is conventionally folded into generic
regression. Keeping it separate is what allows the readiness assessment
to distinguish AI in routine use from AI that is proposed: automated
flake identification and microscopy analysis are, on the evidence of §5,
where AI in this field has actually been deployed rather than proposed,
and folding them into generic regression would make that invisible. And
\texttt{autonomous\_exp} requires a loop that closes on a \emph{real
experiment}: a computational active-learning loop choosing the next DFT
calculation is labelled by the model it uses instead. Conflating the two
would fill the autonomous-experimentation cell with pure-compute work
and erase the distinction this survey turns on.

\section{Positioning relative to existing
surveys}\label{positioning-relative-to-existing-surveys}

Machine learning in 2D materials is already reviewed, and reviewed well.
Ryu et al.~give a \emph{tutorial} review of how ML supports
understanding, discovery and synthesis across the field
\citep{Ryu2022Understanding}; Lu et al.~give a broad recent account of
where the two fields meet \citep{Lu2024When}; Bhowmik and Govind Rajan
review modelling, simulation and ML for chemical vapour deposition
specifically \citep{Bhowmik2022Chemical}; He et al.~trace the arc from
property prediction to inverse design \citep{He2023From}.

This survey is not an attempt to review the same literature better. All
four are narrative reviews: they select exemplary work, organise it by
theme, and argue from it. That is a different instrument from the one
used here, and it answers different questions --- the Chemical Society
Reviews piece describes itself as a tutorial review, which is a still
further remove from enumeration. A narrative review can tell you what
the best work looks like. It cannot tell you what fraction of the field
uses AI at all, which material families and modes of inquiry that
fraction concentrates in, or which cells of the resulting grid are empty
--- because it never had to enumerate the field, only to sample it.

What is missing, and what this survey supplies, is a \emph{systematic,
labelled and reproducible map}: a frame whose recall is measured rather
than asserted, every record in it classified on two axes by a procedure
whose agreement with hand labels is reported per class, and the corpus,
labels and scripts released so the counts can be recomputed. The
contribution is the measurement, not the reading.

Two consequences follow that a reader should hold onto. First, where
this survey's counts disagree with the impression left by the narrative
reviews, the disagreement is itself a finding --- a literature reads as
more AI-saturated than it is, because the papers that use AI are the
ones a review selects. Second, everything here is only as good as its
stated error bars, which is why §2.5 reports bleed per frame category
and per-class agreement rather than a single headline accuracy.

\section{Corpus construction}\label{corpus-construction}

Two-dimensional materials research has no home arXiv category.
Superconductivity has \texttt{cond-mat.supr-con}, high-energy
phenomenology has \texttt{hep-ph}; a survey of either can define its
corpus as \emph{every preprint filed under that category in a window}
and be done. No such category exists here. Graphene physics is filed
under \texttt{cond-mat.mes-hall}, MXene synthesis under
\texttt{cond-mat.mtrl-sci}, twisted-bilayer correlation physics often
under \texttt{cond-mat.str-el}, and 2D photonics under
\texttt{physics.optics}.

This changes what the survey owes the reader. A category-defined frame
involves no judgement, so it need only report \emph{precision} --- how
much of what it swept up is off-topic. A frame assembled by hand also
owes \emph{recall} --- how much of the field it failed to sweep up at
all. We report both.

\subsection{The frame}\label{the-frame}

We measured recall before choosing the frame. Seven probes were written
to cover sub-literatures a 2D-materials survey must not miss ---
twisted/moiré systems, TMD monolayers, MXenes, CVD growth of 2D
materials, 2D-materials databases and high-throughput screening, 2D
magnetism, and graphene --- and run against the arXiv API over the
survey window, yielding 380 unique papers. Because the harvest queries
\texttt{cat:}, which matches cross-lists as well as primary categories,
membership was scored cross-list-inclusively.

{\def\LTcaptype{none} 
\begin{longtable}[]{@{}
  >{\raggedright\arraybackslash}p{(\linewidth - 4\tabcolsep) * \real{0.3333}}
  >{\raggedright\arraybackslash}p{(\linewidth - 4\tabcolsep) * \real{0.3333}}
  >{\raggedright\arraybackslash}p{(\linewidth - 4\tabcolsep) * \real{0.3333}}@{}}
\toprule\noalign{}
\begin{minipage}[b]{\linewidth}\raggedright
candidate frame
\end{minipage} & \begin{minipage}[b]{\linewidth}\raggedright
categories
\end{minipage} & \begin{minipage}[b]{\linewidth}\raggedright
recall
\end{minipage} \\
\midrule\noalign{}
\endhead
\bottomrule\noalign{}
\endlastfoot
\texttt{cond-mat.mes-hall} + \texttt{cond-mat.mtrl-sci} & 2 & 90.5\% \\
\quad + \texttt{cond-mat.str-el} & 3 & 92.6\% \\
\quad + \texttt{physics.app-ph} + \texttt{physics.optics}
(\emph{selected}) & 5 & \emph{96.1\%} \\
\end{longtable}
}

The five-category union was selected. Its 15 remaining misses are
concentrated in \texttt{cond-mat.supr-con} (TMD and MXene
superconductivity), \texttt{physics.comp-ph}, and single papers in
\texttt{cs.CV}, \texttt{quant-ph}, \texttt{math-ph} and \texttt{hep-th}.

Two caveats attach. The estimate is measured against relevance-ranked
probe hits rather than a random sample of all 2D-materials work, so it
describes recall on prominent papers and may overstate it in the tail.
And the probes are arXiv queries, so a sub-literature that avoids arXiv
entirely is invisible to the measurement as well as to the frame: this
bounds recall \emph{within} arXiv, not within the field. The probes were
written before any frame was chosen, and their overlap with the frame's
own categories is not controlled --- a probe hit is more likely to sit
in a frame category than a random paper is, which biases the estimate
optimistically by an amount we cannot quantify.

\subsection{The harvest}\label{the-harvest}

Every arXiv preprint listed under any of the five categories, primary or
cross-listed, submitted between 2021-09-01 and 2026-09-07, harvested
month by month through the arXiv API: \emph{99,167 records} with full
abstracts. Monthly volume exceeds the API's page cap in recent months,
so the harvest paginates; raw per-month, per-page Atom responses are
cached in the release so the harvest reproduces exactly.

\subsection{Bleed, measured per
category}\label{bleed-measured-per-category}

A five-category union bleeds heavily, and reporting the recall gain
without its precision cost would be a shell game. We therefore
hand-labelled a stratified sample of 150 records --- 30 drawn at random
from \emph{within each} frame category, so that every row below is an
unbiased estimate for that category rather than a figure dominated by
the two large \texttt{cond-mat} categories.

{\def\LTcaptype{none} 
\begin{longtable}[]{@{}llll@{}}
\toprule\noalign{}
frame category & off-topic & rate & why it is in the frame \\
\midrule\noalign{}
\endhead
\bottomrule\noalign{}
\endlastfoot
\texttt{cond-mat.mes-hall} & 23/30 & 77\% & core \\
\texttt{cond-mat.mtrl-sci} & 24/30 & 80\% & core \\
\texttt{cond-mat.str-el} & 27/30 & 90\% & recall 90.5\% → 92.6\% \\
\texttt{physics.app-ph} & 29/30 & 97\% & recall 92.6\% → 96.1\% \\
\texttt{physics.optics} & 28/30 & 93\% & (with \texttt{app-ph}) \\
\emph{total} & \emph{131/150} & \emph{87\%} & \\
\end{longtable}
}

Roughly \emph{13\%} of the frame is on-topic, implying on the order of
12,600 on-topic records.

The three categories added to lift recall bleed at 90--97\%. We keep
them because bleed and missing recall are not symmetric costs. Bleed is
removed by the \texttt{off\_topic} label and costs compute --- a bled
paper is one more abstract to classify and nothing else, provided the
off-topic classifier is accurate, which is why its agreement is reported
separately and per category. Missing recall cannot be repaired at any
later stage: a paper never harvested cannot be labelled, counted, or
cited. What this does forbid is reading any denominator off the raw
frame, and no rate in this paper is computed over anything but on-topic
rows.

\subsection{What ``2D'' does not mean}\label{what-2d-does-not-mean}

The dominant failure mode in assembling this corpus is not chemistry, it
is language. ``2D'' names a dimensionality far more often than it names
a class of material. Among the 150 sampled records, papers using
``two-dimensional'' for something that is not a 2D material include
two-dimensional electronic \emph{spectroscopy}, two-dimensional electron
gases in III-V and oxide heterostructures, Lieb and dice \emph{lattice
models}, two-dimensional Fermi gases and cold atoms, and 2D photonic and
mechanical metamaterials. A keyword-defined corpus would have absorbed
all of them.

Two scope decisions follow, and both are choices a different survey
could reasonably make differently:

\emph{The boundary is material identity, not sample thickness.} A paper
is on-topic when its object is a material from the 2D-materials canon
--- the materials named in the nine families of §2.2 --- in any form,
monolayer through bulk single crystal. Measuring the bulk magnon
spectrum of CrSBr to extract its exchange Hamiltonian is 2D-materials
research; the field does it because the monolayer depends on those
parameters. Conversely, a material outside that canon stays off-topic
however layered it is: kagome metals, layered topological insulators,
spin-liquid candidates, cuprates, heavy fermions, layered organic
conductors.

\emph{The cut applies at both ends of dimensionality.} Carbon nanotubes,
boron nitride nanotubes and fullerenes are 1D and 0D objects and are
off-topic, notwithstanding that their chemistry is graphenic or BN.

\section{Labelling}\label{labelling}

\subsection{Relation to a companion
study}\label{relation-to-a-companion-study}

The corpus-construction and labelling pipeline used here --- systematic
arXiv harvest, a two-axis taxonomy sized against counts before being
frozen, language-model labelling validated against a stratified
hand-labelled sample, and the same release discipline --- was developed
by the author for a companion systematic map of AI in superconductivity
research, in preparation at the time of writing. The two studies share
the method and no data: different categories, different windows,
disjoint corpora, and taxonomies that overlap only in the five modes of
inquiry, which are generic to condensed matter. The scripts released
with this paper are the 2D-materials versions.

We note this because the shared machinery is substantial enough that a
reader encountering both should know it is deliberate reuse by one
author rather than convergent design, and because the two-stage cascade,
the \texttt{vision} value and the experiment-in-the-loop definition of
\texttt{autonomous\_exp} are new here and were driven by this field's
own numbers.

\subsection{The whole frame is
labelled}\label{the-whole-frame-is-labelled}

Every one of the 99,167 records is classified by a language-model pass.
No keyword prefilter narrows the set first, and the reason is the same
one that makes recall a reported quantity in §2.4: a prefilter would
reintroduce a recall problem \emph{inside} the frame, where nothing
measures it. 2D papers the keywords happened to miss would simply be
gone, and no downstream number would show it. Labelling everything makes
the frame's measured 96.1\% recall the survey's only recall claim and
leaves no judgement inside it.

Keyword rules are retained, but as a provenance and fallback layer
rather than as the shipped labels: every row carries
\texttt{family\_rule}, \texttt{task\_rule} and \texttt{ai\_method\_rule}
alongside the model's labels, and \texttt{label\_source} records which
applied. Scored against the hand labels on the AI axis, the rules are a
high-recall, low-precision filter --- they miss none of the 44 real AI
papers among 60 rule-negatives, and admit 16 false positives among 60
rule-positives, a precision of 73\%. That profile is the argument for
the model pass: the rules find essentially everything and are wrong
about one in four of what they find.

\subsection{Choosing the model by
measurement}\label{choosing-the-model-by-measurement}

The labelling model was selected by measured agreement against hand
labels, not by reputation or price. Six candidates were scored on the
same prompt and the same rows. The load-bearing axis at selection time
is \texttt{off\_topic}: a union frame is mostly bleed, and a model that
cannot separate 2D-materials work from 2D-anything work is useless
however well it separates graphene from TMDs.

{\def\LTcaptype{none} 
\begin{longtable}[]{@{}lll@{}}
\toprule\noalign{}
model & \texttt{off\_topic} (n=60) & est. cost, full pass \\
\midrule\noalign{}
\endhead
\bottomrule\noalign{}
\endlastfoot
\emph{deepseek-v4-flash (selected)} & \emph{58/60} & \emph{\$4.13} \\
gpt-5.6-luna & 60/60 & \$12.42 \\
qwen3.8-flash & 57/60 & \$7.64 \\
seed-2.0-mini & 56/60 & \$5.43 \\
seed-1.6-flash & 38/60 & \$4.07 \\
gemini-3.5-flash-lite & 58/60 & \$21.34 \\
\end{longtable}
}

Both error directions are reported in the release, not only the
accuracy, because a model that calls everything off-topic scores well on
accuracy alone; \texttt{seed-1.6-flash} fails in the opposite direction,
admitting 60 of 178 off-topic papers.

These are OpenRouter routing names, which resolve to a provider's
current deployment and are not version-pinned, and the costs are that
day's list prices. The comparison is therefore a \emph{selection-time
snapshot}: run 2026-09-08, against the final labelling prompt, whose
sha256 begins \texttt{b1d414d3106aab66}, over all 303 reviewed rows. The
bake-off script imports that prompt live, so re-running it after any
prompt edit measures something else; the hash is what makes the two
distinguishable. The selected model was not the most accurate ---
\texttt{gpt-5.6-luna} scored 60/60 --- but it matched the incumbent's
accuracy at a fifth of its cost, and the accuracy gap between the top
four is one to four papers in sixty.

Two implementation details are worth recording because they cost real
time and would silently distort a replication. First, most current
low-cost models are reasoning models: they spend completion tokens
thinking before emitting content, so a budgeted \texttt{max\_tokens} is
consumed by reasoning, the reply returns with
\texttt{finish\_reason:\ length} and empty content, and the model looks
broken. Four of the six candidates scored zero in a first bake-off for
exactly this reason. Disabling reasoning cut completion tokens four- to
eightfold and all six then ran clean. Second, requests must set
\texttt{max\_tokens} explicitly: without it the API reserves the model's
maximum completion length against the account balance when pricing a
request and refuses whenever that reserve exceeds remaining credit, even
though the call costs a fraction of it.

\subsection{\texorpdfstring{Validation, and what the agreement
figures are agreement
\emph{between}}{Validation, and what the agreement figures are agreement between}}\label{validation-and-what-the-agreement-figures-are-agreement-between}

Three hand-labelled sets validate different things and are deliberately
not pooled. Stratum A (150 rows, 30 drawn at random within each frame
category) is the only stratum from which a rate may be estimated.
Stratum B (153 rows, stratified by rule-family) over-samples rare
families so that per-class recall is informative for the families the
sizing probe flagged as thin, and is therefore valid for per-class
recall only. A separate 120-row set, balanced between rule-positive and
rule-negative rows, validates the AI lens, which a family/task sample
cannot do because AI papers are a few percent of any stratum.

Labelling runs as a \emph{two-stage cascade}, and the reason is
arithmetic rather than fastidiousness. The frame is 87\% off-topic. At
that ratio a small false-admission rate produces as many false on-topic
rows as there are real ones: stage 1 (deepseek-v4-flash) admits 6.1\% of
off-topic papers, which over roughly 86,000 off-topic records is nearly
half again the size of the entire true on-topic set, leaving the
admitted set 30\% contaminated. This is not a model-selection failure
--- the best-scoring model in the bake-off still admits 5.6\%, at five
times the cost.

What licenses a cascade is stage 1's error profile: \emph{zero misses},
on both hand-labelled strata. Its on-topic set is a superset of the
truth, so a second pass over only those rows can remove false admissions
without discarding a real paper. Stage 2 (gpt-5.6-luna) re-examined the
20,012 rows stage 1 admitted and rejected 5,510 of them. A record is
on-topic only if both stages agree; survivors take family, mode and AI
method from stage 2.

{\def\LTcaptype{none} 
\begin{longtable}[]{@{}lll@{}}
\toprule\noalign{}
stratum A (n=150, representative) & stage 1 alone & cascade \\
\midrule\noalign{}
\endhead
\bottomrule\noalign{}
\endlastfoot
misses (real 2D paper discarded) & 0/19 & 0/19 \\
false admissions & 8/131 = 6.1\% of bleed & \emph{3/131 = 2.3\%} \\
contamination of the on-topic set & \emph{30\%} & \emph{14\%} \\
\end{longtable}
}

The cascade is not free. On stratum B it introduces 2 misses in 106
on-topic rows, a combined miss rate of 1.6\% across both strata. We
report that alongside the precision gain rather than only the half that
flatters the design.

\emph{Agreement with hand labels.} Off-topic agreement by frame category
runs 87--100\% (overall 142/150 = 95\% for stage 1). Per-class recall on
the mode axis: characterization 95\%, ab initio 90\%, theory 88\%,
synthesis 76\%, discovery 67\%. On the family axis: \texttt{tmd} and
\texttt{mxene} 100\%, \texttt{other\_2d} 95\%, \texttt{magnetic} 92\%,
\texttt{hbn\_diel} 91\%, \texttt{graphene} 88\%, \texttt{device} 70\%,
\texttt{moire} 69\%, \texttt{general} 43\%. The AI lens scores 90\%
exact, 98\% precision and 87\% recall on its 120-row balanced set.

\texttt{general} at 43\% remains the weakest cell in the study and we do
not smooth it over: it is a residual category, and the model reaches for
a specific family whenever a material is named at all. Counts for
\texttt{general} should be read as a lower bound, and the 21.8\% AI rate
in that family (§5) partly reflects what the category collects ---
material-agnostic methodology, which is where ML-method papers land ---
rather than a property of a material class.

\subsection{Does forcing one mode per paper manufacture the
pattern?}\label{does-forcing-one-mode-per-paper-manufacture-the-pattern}

The mode axis is single-label. A paper that grows a film and then
measures it occupies one cell, and since AI adoption is very uneven
across modes, exclusivity could in principle create the unevenness
rather than reveal it. We tested this directly.

A random sample of 400 on-topic records was relabelled with a primary
mode and an optional secondary, the secondary to be given only where the
primary alone would mislabel the paper. \emph{93 of 400 --- 23\% ---
carry a genuine second mode}, and the overlap falls where one would
predict: of 39 papers whose primary is synthesis, 28 also report
substantial characterization, and 20 of 142 characterization papers also
synthesise.

Counting a paper under its secondary mode as well --- the most generous
reading of the objection --- moves the rates as follows: theory 5.6\% →
6.5\%, ab initio 4.1\% → 3.0\%, discovery 25.0\% → 20.0\%, synthesis
0.0\% → 3.3\%, characterization 2.8\% → 2.3\%.

The ordering survives. Discovery remains several times any other mode
under either counting, and synthesis remains at the bottom. Exclusivity
is not manufacturing the pattern, though it does make the synthesis cell
look emptier than an inclusive count would: 0\% against 3.3\% in this
sample. Two caveats attach. The sample is 400 records, so its own
single-label rates differ from the full corpus (ab initio reads 4.1\%
here against 7.8\% overall) and only the \emph{relative} movement should
be read. And the secondary labels come from the same model family as the
primary ones, so this tests the taxonomy's exclusivity, not the
classifier's independence.

\emph{Annotator disclosure.} The hand labels were produced in two
passes: an automated first pass over all 423 rows, then a full manual
review by the author, who corrected 16 of them. The figures above are
therefore agreement between the classifier and a human-reviewed
standard. They are still single-annotator labels --- one person reviewed
every row, and no inter-annotator agreement is available --- so they
measure agreement with one expert's judgement rather than with a
consensus.

The corrections are instructive about where an abstract-only first pass
fails. Most were mode-axis errors of one kind: classical molecular
dynamics with empirical potentials, inelastic neutron scattering, and
tight-binding plus semiconductor Bloch equations had each been recorded
as \texttt{abinitio}, which the taxonomy reserves for first-principles
calculation. Two were machine-learned potentials named in parts of the
abstract the first pass did not see. One applied the
object-not-motivation rule of §2.2 to a DFT study of Janus TMD
photocatalysis that the first pass had left under \texttt{device}.
Corrections moved family recall for \texttt{general} from 29\% to 43\%
and for \texttt{device} from 60\% to 70\%, and AI-lens precision from
90\% to 98\%; the bleed and contamination figures did not move at all,
because no correction changed a topicality decision.

Four judgement calls are documented in the release and are the ones most
likely to move if a different annotator disagrees: bulk crystals of
canonical 2D materials are on-topic; nanotubes and fullerenes are not;
\texttt{autonomous\_exp} requires a real experiment in the loop; and
hardware built to \emph{run} neural networks does not count as using
one.

\begin{longtable}[]{@{}
  >{\raggedright\arraybackslash}p{(\linewidth - 14\tabcolsep) * \real{0.1250}}
  >{\raggedleft\arraybackslash}p{(\linewidth - 14\tabcolsep) * \real{0.1250}}
  >{\raggedleft\arraybackslash}p{(\linewidth - 14\tabcolsep) * \real{0.1250}}
  >{\raggedleft\arraybackslash}p{(\linewidth - 14\tabcolsep) * \real{0.1250}}
  >{\raggedleft\arraybackslash}p{(\linewidth - 14\tabcolsep) * \real{0.1250}}
  >{\raggedleft\arraybackslash}p{(\linewidth - 14\tabcolsep) * \real{0.1250}}
  >{\raggedleft\arraybackslash}p{(\linewidth - 14\tabcolsep) * \real{0.1250}}
  >{\raggedleft\arraybackslash}p{(\linewidth - 14\tabcolsep) * \real{0.1250}}@{}}
\caption{\emph{Material family by mode of inquiry}, on-topic records
only. This corpus is a systematic seed with no targeted supplement, so
every count is comparable across cells and no row is recency-biased by
construction.}\tabularnewline
\toprule\noalign{}
\begin{minipage}[b]{\linewidth}\raggedright
Family
\end{minipage} & \begin{minipage}[b]{\linewidth}\raggedleft
Theory
\end{minipage} & \begin{minipage}[b]{\linewidth}\raggedleft
Ab init.
\end{minipage} & \begin{minipage}[b]{\linewidth}\raggedleft
Discov.
\end{minipage} & \begin{minipage}[b]{\linewidth}\raggedleft
Synth.
\end{minipage} & \begin{minipage}[b]{\linewidth}\raggedleft
Charac.
\end{minipage} & \begin{minipage}[b]{\linewidth}\raggedleft
Seed
\end{minipage} & \begin{minipage}[b]{\linewidth}\raggedleft
Suppl.
\end{minipage} \\
\midrule\noalign{}
\endfirsthead
\toprule\noalign{}
\begin{minipage}[b]{\linewidth}\raggedright
Family
\end{minipage} & \begin{minipage}[b]{\linewidth}\raggedleft
Theory
\end{minipage} & \begin{minipage}[b]{\linewidth}\raggedleft
Ab init.
\end{minipage} & \begin{minipage}[b]{\linewidth}\raggedleft
Discov.
\end{minipage} & \begin{minipage}[b]{\linewidth}\raggedleft
Synth.
\end{minipage} & \begin{minipage}[b]{\linewidth}\raggedleft
Charac.
\end{minipage} & \begin{minipage}[b]{\linewidth}\raggedleft
Seed
\end{minipage} & \begin{minipage}[b]{\linewidth}\raggedleft
Suppl.
\end{minipage} \\
\midrule\noalign{}
\endhead
\bottomrule\noalign{}
\endlastfoot
Graphene & 1355 & 373 & 40 & 196 & 651 & \emph{2615} & 0 \\
TMDs & 477 & 496 & 29 & 250 & 1260 & \emph{2512} & 0 \\
Moiré / twisted & 1321 & 124 & 5 & 39 & 456 & \emph{1945} & 0 \\
2D magnets \& FE & 577 & 486 & 83 & 116 & 816 & \emph{2078} & 0 \\
hBN \& dielectrics & 75 & 108 & 8 & 94 & 219 & \emph{504} & 0 \\
MXenes & 12 & 81 & 20 & 29 & 26 & \emph{168} & 0 \\
Xenes, oxides, perovskites & 361 & 610 & 143 & 232 & 619 & \emph{1965} &
0 \\
Devices & 396 & 59 & 4 & 269 & 741 & \emph{1469} & 0 \\
Material-agnostic & 557 & 198 & 207 & 79 & 197 & \emph{1238} & 0 \\
\emph{Total} & \emph{5131} & \emph{2535} & \emph{539} & \emph{1304} &
\emph{4985} & \emph{14494} & \emph{0} \\
\end{longtable}

\section{Material families}\label{material-families}

Table 1 gives the full family-by-mode grid; Figure 2 shows how the
families sit in the corpus's own semantic space, and Figure 3(a) how
each has grown. Two structural features are visible before any
individual family is discussed. First, the families differ enormously in
how \emph{concentrated} they are: moiré forms a tight, well-separated
cluster, while graphene and devices are diffuse, their papers spread
across the whole map. A diffuse family is not a weak one --- it means
the material appears as a component in many different kinds of work.
Second, growth rates diverge by almost seventy points across families,
and the fastest and slowest are not the ones a reader would guess.

\begin{figure}
\centering
\pandocbounded{\includegraphics[keepaspectratio,alt={The corpus in its own semantic space. TF-IDF over titles and abstracts, reduced by SVD and projected with t-SNE, coloured by material family. Families differ in how concentrated they are: moiré forms a tight, well-separated cluster, while graphene and devices are diffuse. Labels sit at each family's density peak; where repulsion has moved a label, a leader line returns it to its anchor.}]{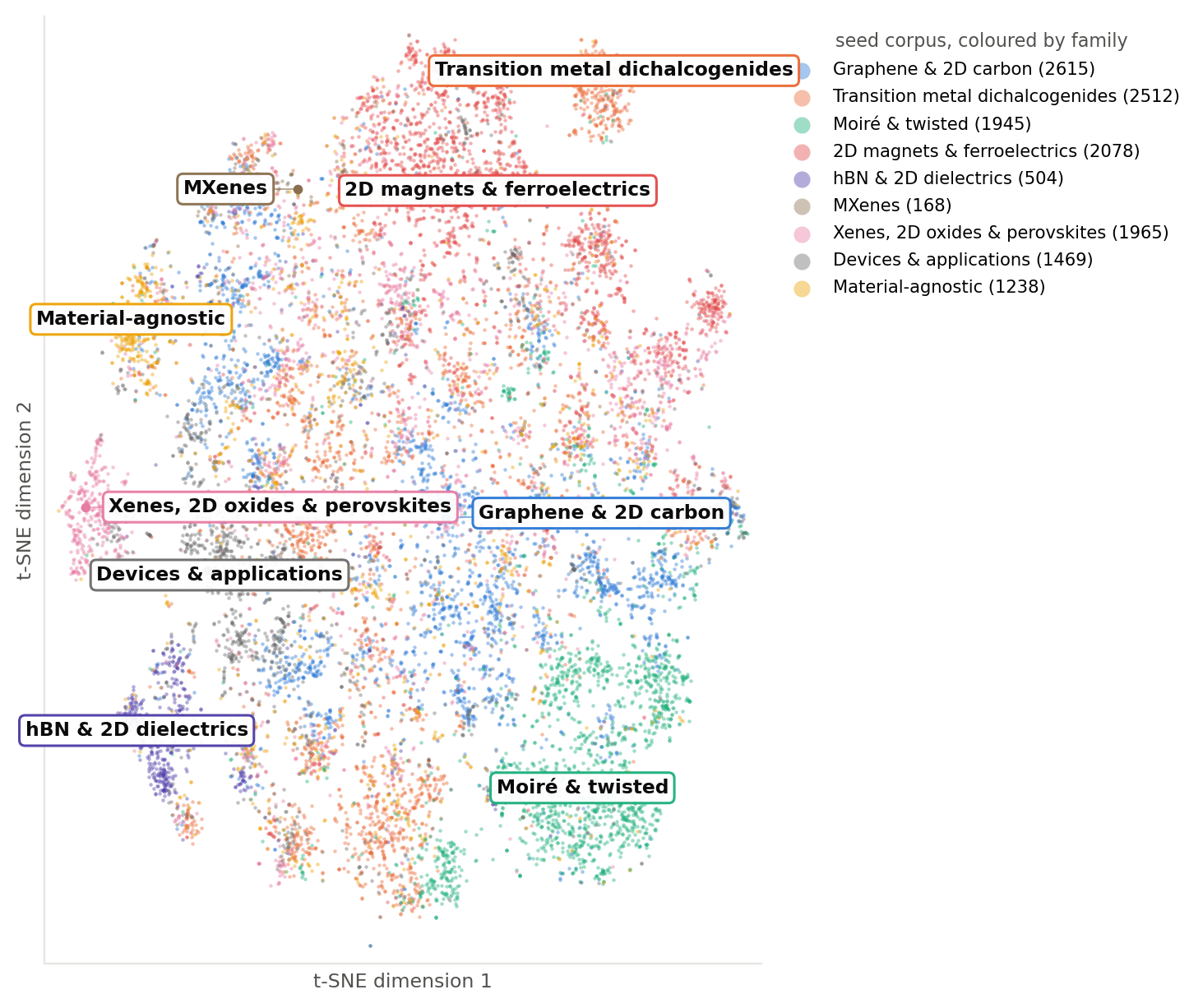}}
\caption{\emph{The corpus in its own semantic space.} TF-IDF over titles
and abstracts, reduced by SVD and projected with t-SNE, coloured by
material family. Families differ in how concentrated they are: moiré
forms a tight, well-separated cluster, while graphene and devices are
diffuse. Labels sit at each family's density peak; where repulsion has
moved a label, a leader line returns it to its anchor.}
\end{figure}

\begin{figure}
\centering
\pandocbounded{\includegraphics[keepaspectratio,alt={Growth, 2021-09 to 2026-09. (a) Material families on a shared vertical scale, ordered by growth. (b) Modes of inquiry on independent scales. Trend lines cover the 19 complete quarters in the window; the two partial quarters at its edges are excluded from the series but not from the paper-count labels, which match Table 1. The fastest-growing mode is synthesis (+33\%), which carries almost no AI; the slowest is discovery (+5\%), which carries the most.}]{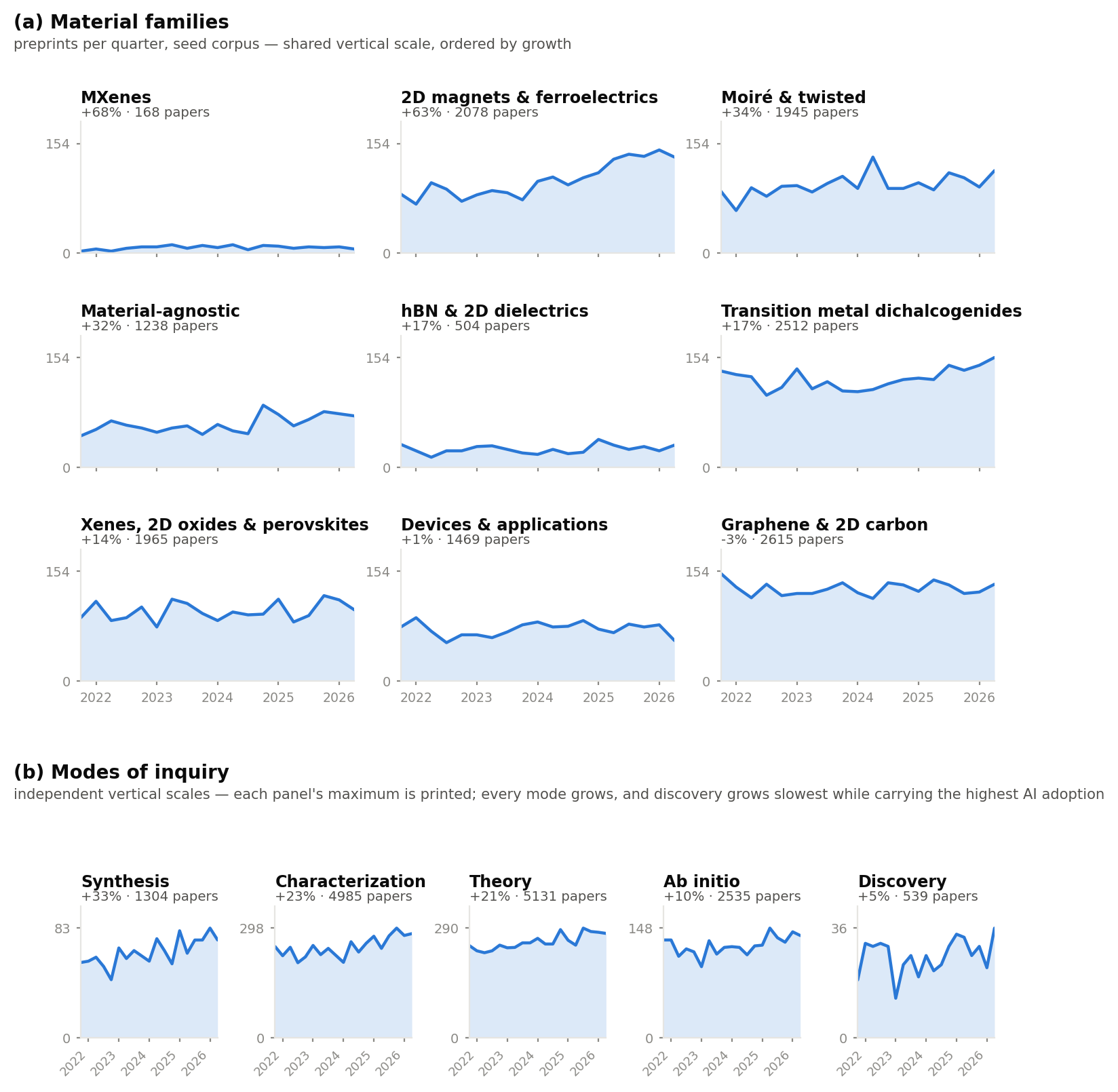}}
\caption{\emph{Growth, 2021-09 to 2026-09.} (a) Material families on a
shared vertical scale, ordered by growth. (b) Modes of inquiry on
independent scales. Trend lines cover the 19 complete quarters in the
window; the two partial quarters at its edges are excluded from the
series but not from the paper-count labels, which match Table 1. The
fastest-growing mode is synthesis (+33\%), which carries almost no AI;
the slowest is discovery (+5\%), which carries the most.}
\end{figure}

\section{Graphene and 2D carbon --- the largest family, and the only
one
shrinking}\label{graphene-and-2d-carbon-the-largest-family-and-the-only-one-shrinking}

2,615 records, 3.5\% with AI, quarterly volume \emph{down 3\%} across
the window --- the only family that contracts.

The contraction is not decline so much as displacement. Graphene papers
have moved off graphene-the-material and onto graphene-the-platform:
rhombohedral multilayers hosting correlated and Chern insulators
\citep{han2023correlated, han2023orbital, sha2023observation},
superconductivity in Bernal bilayers
\citep{wagner2023superconductivity, holleis2023nematicity}, quantum Hall
ferromagnetism \citep{liu2021visualizing}, and Floquet engineering
\citep{lesko2024optical}. Where new carbon materials do appear they are
computational allotropes --- Irida-graphene \citep{junior2022irida} is
the family's best-cited discovery paper --- and \texttt{discovery} is
only 40 of 2,615 records --- 1.5\%, low, though moiré and devices are
lower still. Nanographene spin chains
\citep{zhao2024gapless, zhao2024tunable} are the one thread where
synthesis and theory move together, via on-surface chemistry with atomic
precision.

The family is theory-heavy (1,355 of 2,615) and its AI rate is
unremarkable. Graphene is where the field's intuition was built, and
that maturity shows as a literature that no longer needs to search.

\section{Transition metal dichalcogenides ---
measurement-dominated}\label{transition-metal-dichalcogenides-measurement-dominated}

2,512 records, 2.7\% with AI, +17\%.

TMDs are the most measurement-dominated family in the corpus:
\emph{1,260 of 2,512 records --- half --- are characterization}, against
496 ab initio, 477 theory, 250 synthesis and 29 discovery. The work is
excitonic and optical
\citep{kobayashi2022floquet, liang2022optically, weissflog2023tunable},
charge-density-wave and correlated
\citep{jarc2022cavity, wan2023signatures}, and increasingly concerned
with stacking order and sliding ferroelectricity
\citep{greil2026probing}.

That composition matters for the readiness assessment: a family
generating this much measurement is exactly where vision-based AI should
pay, and TMDs do carry a share of the 81 vision papers. It is also where
machine-learned potentials have begun to be fine-tuned for specific
alloy systems \citep{zhou2026fine}.

\section{Moiré and twisted systems --- the fastest-moving physics,
the thinnest
data}\label{moiruxe9-and-twisted-systems-the-fastest-moving-physics-the-thinnest-data}

1,945 records, 2.7\% with AI, +34\%.

Moiré is the corpus's most distinctive cluster (Figure 2) and its most
lopsided family: 1,321 theory and 456 characterization against \emph{39
synthesis and 5 discovery}. Nothing else in the corpus is so nearly
devoid of making and searching.

The physics is why. The window covers the observation of integer and
fractional quantum anomalous Hall states in twisted MoTe\(_2\)
\citep{xu2023observationa, park2023observation, wang2023fractional},
fractional Chern insulators in magic-angle graphene
\citep{parker2021field, lu2023fractional}, the Haldane Chern insulator
in a moiré lattice \citep{zhao2022realization}, twist-tuned multiband
topology \citep{foutty2023mapping}, and superconducting diodes
\citep{diezmerida2021magnetic}. This is among the most consequential
physics in condensed matter in the period.

For AI the family is close to a worst case, and instructively so. Its
objects are continuum models with a twist angle as a continuous
parameter; no database enumerates moiré structures; and the relevant
supercells are too large for routine first principles. Where computation
does enter, it enters through machine-learned potentials built
specifically to separate intra- from interlayer interactions
\citep{georgaras2025accurate}, because generic bulk-trained potentials
do not describe interlayer binding well. The family with the most
exciting physics has the least tractable data.

\section{2D magnets and ferroelectrics --- fast growth, least
AI}\label{d-magnets-and-ferroelectrics-fast-growth-least-ai}

2,078 records, \emph{1.0\% with AI --- the lowest of any family}, +63\%,
the second-fastest growth.

The growth is driven almost entirely by altermagnetism, a phase concept
that barely existed at the start of the window and now permeates the
family
\citep{mazin2023induced, li2025twob, s2026vacancy, zhou2026imaging}.
Alongside it sit the established 2D magnets --- CrSBr magneto-excitonics
\citep{komar2024colossal}, CrCl\(_3\) ordering \citep{mazitov2026short},
NiI\(_2\) multiferroicity \citep{wu2023layer} --- and sliding
ferroelectricity \citep{meng2022sliding}.

The conjunction of the fastest-but-one growth with the lowest AI rate is
worth stating plainly. It is not that the family lacks computable
targets; ab initio is 486 records. It is that the field is in a phase of
conceptual sorting --- deciding what altermagnetism \emph{is} and which
materials have it --- and that is not a task a surrogate model performs.
The one prominent exception proves it: AI-accelerated discovery of
altermagnetic materials \citep{gao2023ai} is a screening paper, and
screening is what AI does here.

\section{Xenes, 2D oxides and perovskites --- the computational
family}\label{xenes-2d-oxides-and-perovskites-the-computational-family}

1,965 records, 3.8\% with AI, +14\%.

This is the corpus's most computational family: \emph{610 of 1,965 are
ab initio}, more than any other family in absolute terms, and 143 are
discovery, second only to material-agnostic work. The composition
follows from what the family is --- a residual category of materials
that are mostly \emph{predicted} rather than exfoliated: elemental
monolayers, 2D halide perovskites, novel binary compounds. It is also,
by construction, the least coherent family, and its counts should be
read as a floor for several small material classes rather than as one
object.

\section{Devices and applications --- flat, and
fabrication-heavy}\label{devices-and-applications-flat-and-fabrication-heavy}

1,469 records, 2.7\% with AI, \emph{+1\% --- effectively flat}.

Composition is unlike any other family: 741 characterization and
\emph{269 synthesis}, the largest synthesis count in the corpus, against
only 4 discovery records. Device work is where fabrication actually
happens, and the flat growth against a field growing overall suggests
the device literature is being counted elsewhere as the underlying
physics matures --- or that 2D devices remain a specialist activity
rather than an expanding one.

\section{hBN and 2D dielectrics --- small, and unusually
synthetic}\label{hbn-and-2d-dielectrics-small-and-unusually-synthetic}

504 records, 3.0\% with AI, +17\%.

The smallest family but one, and distinctive in its mode mix: 94 of 504
are synthesis, proportionally more than graphene or TMDs. Almost all of
it is defect engineering for quantum emitters --- creating colour
centres at chosen sites by ion implantation and irradiation, then
measuring what was made \citep{langle2024defect}. hBN is also the
field's universal substrate, which means much of its importance to other
families is invisible in its own row.

\section{MXenes --- fastest growth, highest AI adoption of any real
family}\label{mxenes-fastest-growth-highest-ai-adoption-of-any-real-family}

168 records, \emph{7.1\% with AI --- the highest outside
material-agnostic work}, and \emph{+68\%, the fastest growth in the
corpus}.

MXenes are the smallest family and the only one where all three signals
point the same way: rapid growth, high computational content (81 of 168
are ab initio), and the highest AI rate among real materials. The reason
is combinatorial. An MXene is M\(_{n+1}\)X\(_n\)T\(_x\) --- a transition
metal, a carbon or nitrogen layer, and a surface termination --- and the
composition space this defines is large, discrete, and cheap to
enumerate with DFT. That is precisely the shape of problem a surrogate
model or a high-throughput screen is good at, and the family's numbers
show the field acting on it.

The counts here are small enough to be fragile: 168 records means a
swing of a dozen papers moves the rate by several points, and the sizing
probe that set the taxonomy flagged MXenes as the thinnest family kept.
We report the signal and its width together.

\section{Material-agnostic work}\label{material-agnostic-work}

1,238 records, 21.8\% with AI, +32\%.

This is not a material family and should not be read as one. It collects
formalism, methodology, instrumentation and database work, and it is
where machine-learning method papers land: 128 of its 207 discovery
records are AI-tagged. Its high AI rate is a property of the category,
and §5 separates it from every mode-level rate for that reason.

\section{Assessment}\label{assessment}

The families divide on a line that is not the one the field's own
taxonomy draws. On one side are materials whose research object is a
\emph{composition} --- MXenes, the Xene and perovskite group, and to a
degree the magnets --- where the space is discrete, enumerable, and
computable, and where AI adoption is measurably higher. On the other are
materials whose research object is a \emph{structure or a state} ---
moiré superlattices, rhombohedral graphene stacks, correlated phases ---
where the interesting variable is continuous, the supercells are large,
and no database enumerates the possibilities. AI has entered the first
group and barely touched the second, and this holds regardless of how
exciting the physics is: moiré carries the period's most consequential
results and one of its lowest AI rates.

\section{Modes of inquiry and their data
infrastructure}\label{modes-of-inquiry-and-their-data-infrastructure}

The mode axis asks how the work was done, and the answer determines what
kind of data the work leaves behind. That is the pivot of this survey:
AI needs data with a particular shape, and the five modes produce data
of five very different shapes.

\section{Theory: 5,131 records, and no target
quantity}\label{theory-5131-records-and-no-target-quantity}

The largest mode, 2.0\% AI --- and 1.1\% once material-agnostic work is
separated out, the lowest in the corpus. Theory here means continuum and
tight-binding models of moiré bands, symmetry analysis of altermagnetic
phases, exciton and polariton formalism.

The reason AI barely enters is structural rather than cultural.
Supervised learning needs a target quantity that is defined for many
systems and known for some of them. Theory in this field produces
\emph{understanding of a mechanism}, which is not a number attached to a
material. Where it does produce numbers, they are model parameters that
already come from fitting. The one AI method with a genuine theory home
--- neural quantum states, 17 of its 19 corpus papers in theory ---
works precisely because it does not need labelled data: it variationally
minimises an energy.

\section{Ab initio: 2,535 records, and the field's mature
pipeline}\label{ab-initio-2535-records-and-the-fields-mature-pipeline}

7.8\% AI, and 6.8\% within real material families --- the highest rate
of any mode outside discovery. This is where machine-learned interatomic
potentials live: \emph{152 of the corpus's 184 GNN-and-potential
papers}.

The reason is a virtuous loop that exists here and nowhere else in the
field. A DFT calculation generates its own labels; a potential fitted to
those labels reproduces them at a fraction of the cost; and the
potential's error is checkable against more DFT. Cost of validation is
near zero, and adoption follows cost of validation rather than
scientific stakes --- a pattern that recurs across every mode below.

The limitation is equally structural. Universal potentials --- MACE
\citep{Batatia2022MACE}, CHGNet \citep{Deng2023CHGNet}, M3GNet
\citep{Chen2022Universal}, NequIP \citep{Batzner2022E3equivariant}, and
the GNoME-derived models \citep{Merchant2023Scaling} --- are trained
overwhelmingly on bulk inorganic crystals, where bonding is covalent,
ionic or metallic. Layered materials are held together by dispersion,
and interlayer binding is exactly the regime such training sets
under-sample. The corpus contains a direct response: a split
intra-/interlayer potential built because generic potentials do not
transfer to twisted layered systems \citep{georgaras2025accurate}, and
fine-tuning of universal potentials for specific 2D alloy systems
\citep{zhou2026fine}. Whether a bulk-trained universal potential
describes 2D interlayer physics is an open and directly testable
question, and it is the single most consequential technical question for
AI in this field.

\section{Discovery: 539 records, the smallest mode and the most
AI-saturated}\label{discovery-539-records-the-smallest-mode-and-the-most-ai-saturated}

34.0\% AI overall, 16.6\% within real material families --- and, at 539
records, the smallest mode in the corpus by a factor of two and a half.
Discovery is also the \emph{slowest-growing} mode, at +5\% (Figure 3b),
which sits oddly beside its AI saturation.

The data infrastructure here is genuinely mature, and it is the
strongest asset 2D materials has. C2DB curates computed properties for
more than four thousand atomically thin materials
\citep{Haastrup2018Computational, Gjerding2021Recent}. 2DMatPedia holds
over six thousand monolayer structures from both top-down and bottom-up
construction \citep{Zhou20192DMatPedia}. JARVIS spans forty thousand
materials and roughly a million computed properties, with a 2D subset
supporting screens over a thousand candidates
\citep{Choudhary2020Joint, Choudhary2017Highthroughput}.

The Materials Cloud 2D database deserves its funnel quoted in full,
because it is the most informative single number in this section
\citep{Mounet2018Twodimensional}: starting from \emph{108,423}
experimentally known three-dimensional compounds, \emph{5,619} are
identified as layered by geometric and bonding criteria; \emph{1,036}
are easily exfoliable; and \emph{258} --- those with at most six atoms
per cell --- are comprehensively characterised. Four orders of magnitude
separate ``known compound'' from ``characterised in the 2D limit'', and
each step loses a different thing: crystallography, then energetics,
then affordability.

Two consequences follow. First, any claim that 2D materials possesses a
large computational corpus should be stated against the bottom of that
funnel, not the top. Second, and more constraining: these databases
enumerate materials derived from compounds that are \emph{already
experimentally known}. Discovery over them is the identification of
exfoliable subsets of known chemistry, not the invention of new
chemistry --- which is a real and useful thing, and a narrower thing
than the word ``discovery'' implies.

\section{Synthesis: 1,304 records, the fastest-growing mode, and
almost no machine-readable
trace}\label{synthesis-1304-records-the-fastest-growing-mode-and-almost-no-machine-readable-trace}

2.6\% AI, 2.2\% within real material families, and \emph{+33\% --- the
fastest-growing mode in the corpus} (Figure 3b).

The work is what one would expect and what the databases do not contain:
CVD and on-surface growth \citep{cartoceti2026iron}, doping of
large-scale 2D ferromagnets \citep{khan2026tuning}, new exfoliation
routes \citep{holleis2026cryogenic}, atomically precise on-surface
chemistry \citep{zhao2024tunable, delgado2023low}, and reports of new 2D
compounds made rather than predicted \citep{nair20221t}.

Here is the asymmetry this survey exists to name. Every resource listed
under discovery above is computational: they enumerate structures and
compute ground-state properties. \emph{None of them records what was
actually made} --- growth temperature, precursor, substrate, carrier
gas, anneal, yield, defect density, or, most valuable of all, the
attempts that failed. There is no 2D analogue of a reaction database. A
synthesis paper deposits its parameters in a methods paragraph, in
prose, in units chosen by the authors, and that is where they stay.

So the field's fastest-growing mode is the one whose output is least
machine-readable, and the AI rate follows: 2.2\%. This is not a story
about researchers being slow to adopt. It is a story about a mode of
inquiry that does not currently emit training data.

\section{Characterization: 4,985 records, abundant data in unusable
form}\label{characterization-4985-records-abundant-data-in-unusable-form}

2.5\% AI, 1.8\% within real material families --- the second-lowest rate
--- across the corpus's second-largest mode.

The paradox is sharper here than anywhere else. Characterization
generates more raw data than any other mode: STM and TEM image stacks,
Raman and photoluminescence maps, ARPES volumes, transport curves.
Instruments label their own output, which is the condition that made ab
initio tractable for AI. And AI \emph{has} entered, in the one form the
data supports: 81 of the corpus's 97 vision papers are here (§5).

What holds the rate down is that the data, though abundant, is not
organised. It lives on instrument computers in vendor formats, is
published as figures rather than arrays, and is rarely deposited. A
deep-learning model for identifying 2D materials from Raman spectra
\citep{qi2023deep} is trained on data its authors collected; nothing
lets the next group build on it. The bottleneck is not the absence of
data but the absence of \emph{released} data.

\section{Assessment}\label{assessment-1}

Ranking the modes by AI adoption within real material families gives
discovery (16.6\%), ab initio (6.8\%), synthesis (2.2\%),
characterization (1.8\%), theory (1.1\%). Ranking them by cost of
checking a prediction gives almost the same order. Where a claim can be
tested by a calculation, AI is present; where testing requires an
experiment, or where there is no target quantity at all, it is not.

Two of these cells are the ones worth intervening on, and they fail for
opposite reasons. Characterization has the data and has not released it.
Synthesis emits no data at all. The first is a publishing-practice
problem and could be fixed this year; the second is a
measurement-infrastructure problem and cannot.

\section{What AI has actually done in 2D
materials}\label{what-ai-has-actually-done-in-2d-materials}

\section{How rare it still is}\label{how-rare-it-still-is}

Of the 14,494 on-topic records, \emph{643 use a machine-learning method
in their own work --- 4.4\%}. That is the whole of it: after five years,
nineteen papers in twenty in this field are done without any AI at all.

The rate is not uniform, and the variation is the finding rather than
the average.

{\def\LTcaptype{none} 
\begin{longtable}[]{@{}llll@{}}
\toprule\noalign{}
mode of inquiry & papers & with AI & rate \\
\midrule\noalign{}
\endhead
\bottomrule\noalign{}
\endlastfoot
discovery & 539 & 183 & \emph{34.0\%} \\
ab initio & 2,535 & 197 & 7.8\% \\
synthesis & 1,304 & 34 & 2.6\% \\
characterization & 4,985 & 125 & 2.5\% \\
theory & 5,131 & 104 & 2.0\% \\
\end{longtable}
}

One qualification has to come before any reading of that table, because
without it the headline is an artefact. The \texttt{general} family
collects material-agnostic work --- formalism, methodology, databases,
instrumentation --- and is therefore where machine-learning
\emph{methods} papers land by construction. Separating it changes the
magnitudes substantially:

{\def\LTcaptype{none} 
\begin{longtable}[]{@{}lll@{}}
\toprule\noalign{}
mode & AI in real material families & AI in \texttt{general} \\
\midrule\noalign{}
\endhead
\bottomrule\noalign{}
\endlastfoot
discovery & \emph{55/332 = 16.6\%} & 128/207 = 61.8\% \\
ab initio & 158/2,337 = 6.8\% & 39/198 = 19.7\% \\
synthesis & 27/1,225 = 2.2\% & 7/79 = 8.9\% \\
characterization & 84/4,788 = 1.8\% & 41/197 = 20.8\% \\
theory & 49/4,574 = 1.1\% & 55/557 = 9.9\% \\
\end{longtable}
}

The ranking survives; the magnitude halves. Discovery still leads ab
initio by a factor of two and a half and synthesis by seven and a half.
But 128 of the 183 AI-tagged discovery papers are not about 2D materials
in any specific sense: they are LLM-driven materials generation
\citep{gruver2024fine, yan2025invariant}, cloud-scale screening
pipelines \citep{chen2024accelerating}, agentic materials scientists
\citep{ni2024matpilot}, and property-prediction benchmarks
\citep{rubungo2024llm4mat}, cross-listed into this frame because 2D
materials are one of the spaces they enumerate. They are a literature
\emph{alongside} the field rather than \emph{of} it. We report both
figures throughout: 34\% describes the corpus as harvested, 17\% the
field as practised.

\begin{figure}
\centering
\pandocbounded{\includegraphics[keepaspectratio,alt={AI method by mode of inquiry, over the 643 AI-tagged records. Each method occupies one cell and touches almost nothing else. Zeros are printed rather than left blank: the empty cells are the finding, not missing data.}]{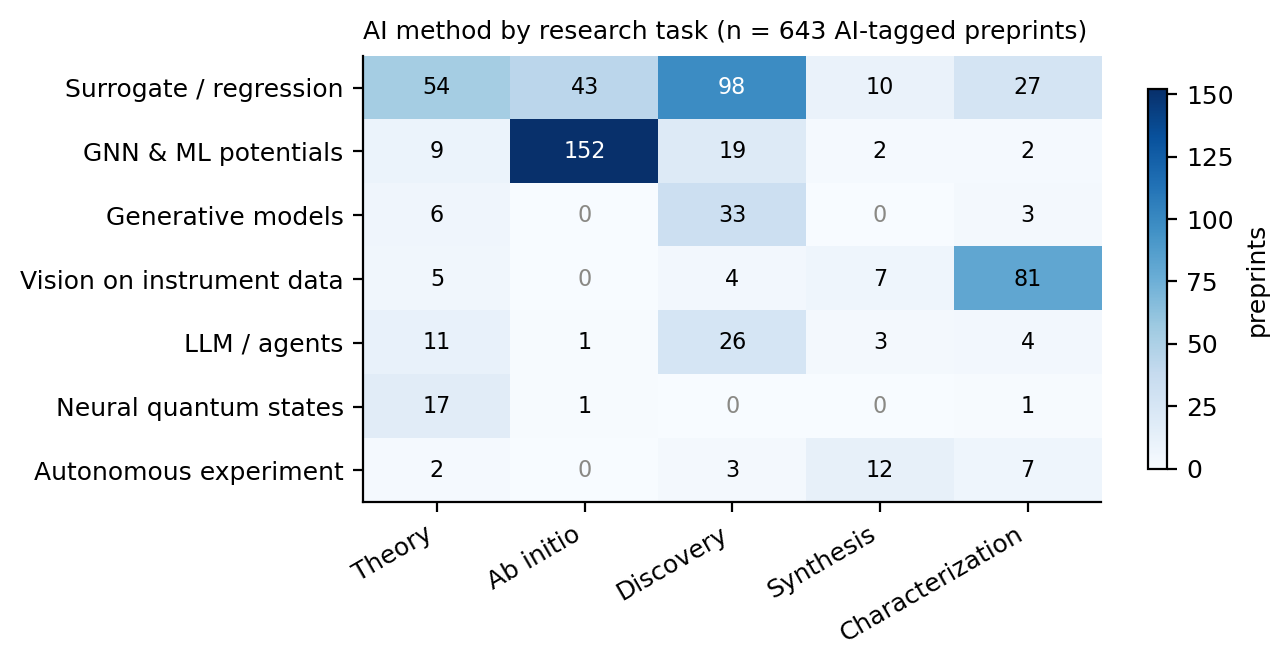}}
\caption{\emph{AI method by mode of inquiry}, over the 643 AI-tagged
records. Each method occupies one cell and touches almost nothing else.
Zeros are printed rather than left blank: the empty cells are the
finding, not missing data.}
\end{figure}

\section{Each method has a home, and the homes do not
overlap}\label{each-method-has-a-home-and-the-homes-do-not-overlap}

Figure 4 shows the AI-method-by-mode matrix, and its most useful
property is how sparse it is. Methods are not interchangeable across
modes; each has one cell it occupies and several it does not touch at
all.

{\def\LTcaptype{none} 
\begin{longtable}[]{@{}llllll@{}}
\toprule\noalign{}
& theory & ab initio & discovery & synthesis & characterization \\
\midrule\noalign{}
\endhead
\bottomrule\noalign{}
\endlastfoot
surrogate / regression & 54 & 43 & \emph{98} & 10 & 27 \\
GNN \& ML potentials & 9 & \emph{152} & 19 & 2 & 2 \\
generative models & 6 & 0 & \emph{33} & 0 & 3 \\
vision on instrument data & 5 & 0 & 4 & 7 & \emph{81} \\
LLM / agents & 11 & 1 & 26 & 3 & 4 \\
neural quantum states & 17 & 1 & 0 & 0 & 1 \\
autonomous experiment & 2 & 0 & 3 & \emph{12} & 7 \\
\end{longtable}
}

Machine-learned interatomic potentials do calculations (152 of 184 in ab
initio) and almost nothing else: two papers apply them to synthesis, two
to characterization. Generative models exist only where a candidate
space is being searched --- 33 in discovery, and a measured zero in both
ab initio and synthesis. Neural quantum states are a theory instrument,
17 of 19. And the only method whose loop closes on a real experiment,
\texttt{autonomous\_exp}, is \emph{24 papers in 14,494}, half of them in
synthesis.

Surrogate regression is the exception to the one-home pattern: it is the
general-purpose tool, spread across every mode wherever a scalar
property can be fitted from a descriptor vector. Its 98 discovery papers
rank candidate materials; its 43 ab initio papers predict what a
calculation would otherwise return. The technique is mature in the wider
materials-ML literature --- interfacial thermal resistance, which
governs heat flow across van der Waals contacts, has been predicted this
way with careful descriptor selection \citep{Tian2021Descriptor} and
with ensemble models \citep{Chen2021Predicting} --- and inside 2D
materials it concentrates where a large candidate space needs ordering
rather than where a single system needs understanding.

\section{Characterization is where AI is routinely
deployed}\label{characterization-is-where-ai-is-routinely-deployed}

The largest single cell in the matrix after ML potentials is vision on
instrument data in characterization: \emph{81 papers}, and it is the one
place in this survey where the work reads as routinely deployed rather
than proposed. We mean something specific by that: the papers describe a
model in ordinary laboratory use on the authors' own instruments, report
throughput or accuracy against manual analysis rather than against a
held-out split alone, and in several cases release the tool. That is a
weaker standard than a shared benchmark --- none exists here --- and a
stronger one than a demonstration. The applications are unglamorous and
specific. Deep learning identifies 2D materials from Raman spectra
without manual feature extraction \citep{qi2023deep}. Convolutional
models reconstruct high-dimensional electronic structure from
four-dimensional ARPES datasets whose analysis is otherwise
expert-dependent and slow \citep{zhang2026machine}. Image analysis
correlates defect spectra with specific point defects in irradiated
monolayer hBN \citep{langle2024defect}. Generative models perform
cross-modal characterization of MoS\(_2\) films, predicting one
measurement from another \citep{moses2025cross}.

This concentration is the reason \texttt{vision} is a separate value in
our taxonomy rather than being folded into generic regression, as
condensed-matter AI taxonomies conventionally do. Under the conventional
scheme these 81 papers would be scattered among 232 \texttt{surrogate}
entries and the field's one working application would be statistically
invisible.

A second thread runs through the same cell: language-model agents
operating instruments. Autonomous microscopy driven by LLM agents
\citep{mandal2024autonomous}, multi-agent workflows designed to preserve
serendipitous observations rather than optimise them away
\citep{yao2025operationalizing}, and LLMs combined with instrument APIs
for experiment design \citep{liu2024synergizing}. These are early ---
single-digit citations, mostly 2024--2025 --- but they are pointed at
the same target: the analysis bottleneck, not the making bottleneck.

\section{Synthesis: thirty-four papers, and what they are actually
about}\label{synthesis-thirty-four-papers-and-what-they-are-actually-about}

Synthesis carries 1,304 papers and 34 with any AI method:
\texttt{autonomous\_exp} 12, \texttt{surrogate} 10, \texttt{vision} 7,
\texttt{llm} 3, \texttt{gnn\_potential} 2. At 2.6\% it is not the empty
cell we expected to find, and it sits level with characterization and
theory. What is instructive is not the rate but the composition, and
reading the 34 by citation rank is misleading: citation counts favour
2021--2022 work, and the growth-related papers are almost all from
2025--2026.

\emph{Twelve autonomous-experiment papers, and about half close a loop
on growth.} Bayesian polymorph selection in molecular-beam epitaxy of
In\(_2\)Se\(_3\) \citep{trice2026machine}, a data-and-knowledge
framework for experiment-efficient ReSe\(_2\) chemical vapour deposition
\citep{huang2026data}, multi-modal analysis of GaSe MBE growth
conditions \citep{yu2026multi}, autonomous synthesis of the
MnBi\(_{2n}\)Te\(_{3n+1}\) family by CVD \citep{zhang2025synthesisa}, an
embodied experimentalist for quantum materials \citep{shi2026qumus}, and
adaptive AI-driven graphene growth \citep{sabattini2024adaptive} are all
genuine propose--grow--measure loops. The rest of the twelve optimise
processes rather than growth: perovskite photovoltaic manufacturing
\citep{zhang2024precise}, nanoplatelet solution synthesis
\citep{lampe2022machine}, graphene suspensions
\citep{bash2021accelerated}, robotic exfoliation and assembly
\citep{yang2024autonomous, li2026ai, davari2026advances}.

\emph{Seven vision papers, and two of them watch growth.} The main
channel is still fabrication, transfer and identification --- nanopore
drilling with automated pore-edge classification
\citep{macha2022high, boebinger2023direct}, tabletop exfoliation with
flake identification \citep{courtney2024automated}, autonomous defect
fabrication \citep{wu2025autonomous}, and Raman mapping of transfer
quality \citep{luthi2026step}. But in-situ optical imaging now tracks
hundreds of MoS\(_2\) grains through CVD to extract a growth mechanism
\citep{arifurrahman2026revealing}, and RHEED image featurisation
predicts orientation and doping during synthesis
\citep{price2024predicting}. Vision has reached the growth chamber, not
only the glovebox.

\emph{What is still absent is a loop closed on a material nobody has
grown.} Every autonomous-growth paper above operates on a material the
field already knows how to make: the loop optimises conditions, selects
a polymorph, or improves yield for In\(_2\)Se\(_3\), ReSe\(_2\), GaSe,
MnBi\(_{2n}\)Te\(_{3n+1}\), graphene. That is real and useful
automation, and it is a different problem from proposing a growth route
for a monolayer that has only ever existed in a database. The paper that
names the harder goal calls it a direction rather than a result ---
\emph{Towards Autonomous 2D Materials Growth}
\citep{sabattini2024adaptive} --- and one further paper closes the loop
entirely in simulation, on an atomistic surrogate rather than an
instrument \citep{bagchi2025demand}, which the taxonomy of §2.2 records
as \texttt{surrogate} rather than \texttt{autonomous\_exp} for exactly
this reason.

So the honest statement is narrower than ``AI has not entered
synthesis'' and sharper than the raw 2.6\%. Closed-loop growth exists,
is recent, and works --- on materials whose growth was already solved.
The gap is between optimising a known synthesis and discovering an
unknown one, and nothing in five years of this corpus crosses it.

\section{The critical literature}\label{the-critical-literature}

Scepticism about AI for materials is a first-class part of this
literature rather than a footnote to it, and some of the sharpest of it
sits inside this corpus rather than outside. \emph{Are LLMs Ready for
Real-World Materials Discovery?} \citep{miret2024llms} is among the
most-cited AI papers in the frame. Benchmarking work finds that
standardised evaluation of LLM property prediction barely exists
\citep{rubungo2024llm4mat}. Outside the corpus, Cheetham and Seshadri
ask whether large-scale generative discovery yields materials that are
both new and synthesisable \citep{Cheetham2024Artificial}; Leeman and
colleagues document the distance between high-throughput prediction and
autonomous synthesis \citep{Leeman2024Challenges}; Gao and Coley pose
the same question for generated molecules
\citep{Gao2020Synthesizability}; and Kapoor and Narayanan catalogue the
leakage failure modes that inflate reported accuracy across ML-based
science \citep{Kapoor2023Leakage}.

The leakage question is not hypothetical for this field. 2D property
datasets are built from databases whose entries share parent compounds
--- C2DB and MC2D both derive monolayers from bulk crystals --- so a
random train/test split can place a monolayer and its own parent, or two
monolayers of the same prototype, on opposite sides of the split. We did
not find a paper in this corpus that audits 2D property-prediction
benchmarks for this specific failure, and we flag its absence rather
than assert it does not exist.

\section{Assessment}\label{assessment-2}

Three things are true at once. AI has entered 2D materials at 4.4\%
overall, and in the material families themselves the honest range is
1--17\% depending on the mode. It has concentrated where a prediction
can be checked by a calculation --- ab initio and discovery --- and
where an instrument generates its own labels --- characterization by
vision. And it has entered synthesis in a narrower sense than the phrase
implies: closed-loop growth exists and works --- in molecular-beam
epitaxy of In\(_2\)Se\(_3\), chemical vapour deposition of ReSe\(_2\)
and of the MnBi\(_{2n}\)Te\(_{3n+1}\) family --- on materials whose
growth was already solved. The method that closes a loop on a real
experiment appears twenty-four times in a corpus of fourteen and a half
thousand, and not once on a material that had never been grown.

\section{An AI-readiness assessment}\label{an-ai-readiness-assessment}

\section{What is being scored, and what it is
not}\label{what-is-being-scored-and-what-it-is-not}

Sections 3 to 5 measured. This section judges. The distinction matters
and we mark it in the figure itself: the scores in Figure 5 are
\emph{author judgement, not measurement}, and the appendix carries the
reasoning cell by cell so a reader can disagree with a specific score
rather than with the exercise.

Each cell of the family-by-mode grid that this survey discusses is
scored on three axes, 0 to 3:

\begin{itemize}
\tightlist
\item
  \emph{Data availability} --- is there a released, machine-readable
  body of examples for this cell? Not ``does the field generate data'',
  but ``can someone outside the group that produced it train on it''.
\item
  \emph{Benchmark maturity} --- is there a shared task with a held-out
  set that competing methods are evaluated on?
\item
  \emph{Cheap validation} --- how expensive is it to check a prediction?
  A calculation scores 3; an experiment that takes a graduate student a
  month scores 0.
\end{itemize}

A fourth field records the \emph{binding bottleneck}: the thing that
would have to change first for AI to matter more in that cell, one of
data, compute, theory, or experiment.

We do not score scientific importance, and the assessment should not be
read as ranking research by worth. Moiré theory scores low here and is
among the most consequential physics in the corpus.

\section{The three regimes}\label{the-three-regimes}

\begin{figure}
\centering
\pandocbounded{\includegraphics[keepaspectratio,alt={AI readiness by taxonomy cell. Scores are author judgement, not measurement; the appendix gives the reasoning cell by cell. Cells sort into three regimes: ready and used (bottleneck compute), data-limited (bottleneck released data), and blocked on experiment --- where every synthesis cell sits.}]{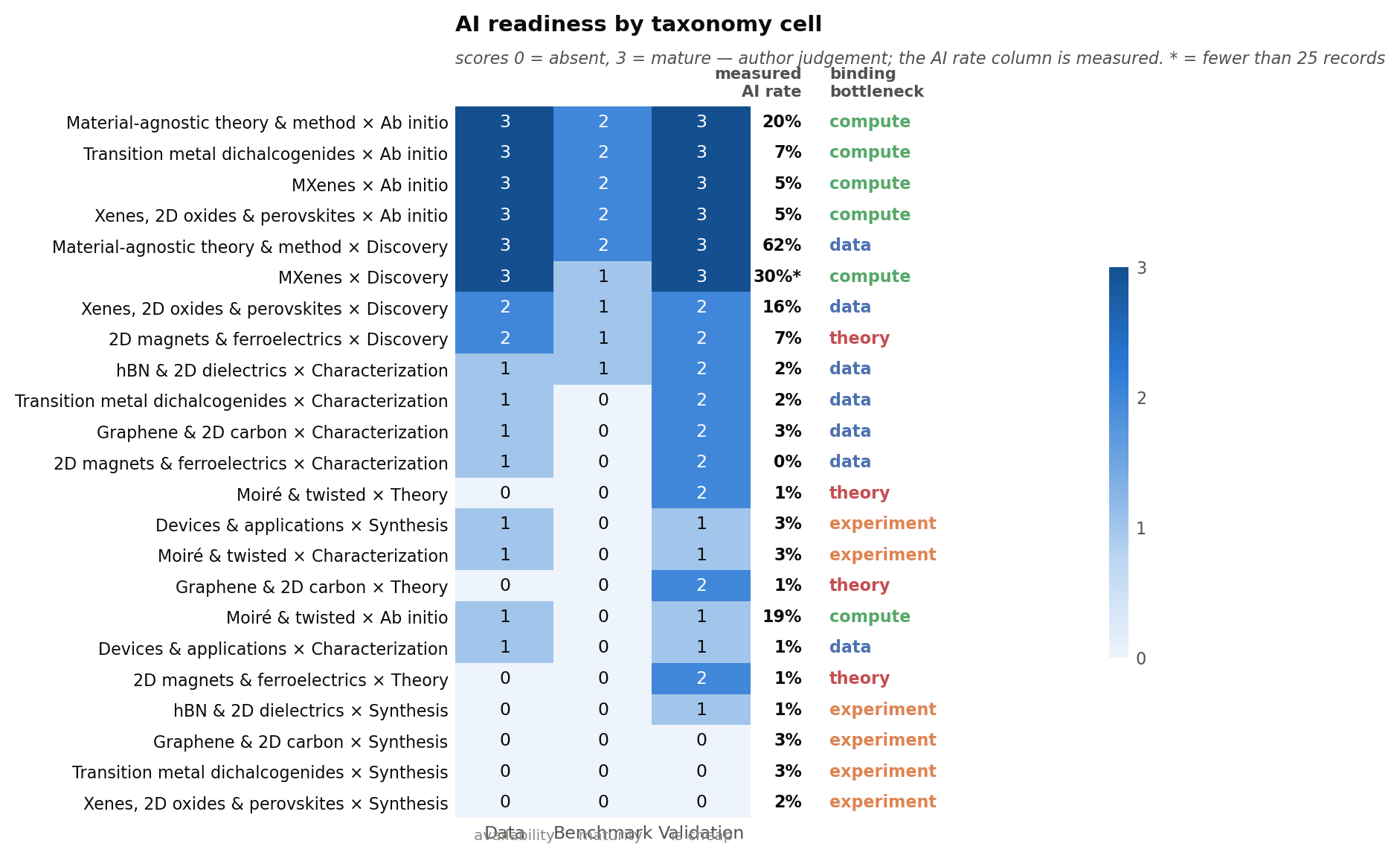}}
\caption{\emph{AI readiness by taxonomy cell.} Scores are author
judgement, not measurement; the appendix gives the reasoning cell by
cell. Cells sort into three regimes: ready and used (bottleneck
compute), data-limited (bottleneck released data), and blocked on
experiment --- where every synthesis cell sits.}
\end{figure}

Figure 5 sorts the cells by total score, and they fall into three groups
with almost no overlap.

\emph{Ready, and being used.} Ab initio across \texttt{general},
\texttt{tmd}, \texttt{mxene} and \texttt{other\_2d} scores 3/2/3, and
MXene discovery scores 3/1/3. These are the cells where a prediction is
checked by a calculation, where the databases of §4 supply examples, and
where universal potentials give a starting point. The measured AI rates
confirm it: ab initio is 6.8\% within material families, discovery
16.6\%, and machine-learned potentials put 152 of their 184 papers here.
The bottleneck in these cells is compute, which is the most tractable
bottleneck there is --- it yields to money and to better potentials.

\emph{Data-limited, and one publishing decision away.} Characterization
across \texttt{tmd}, \texttt{graphene}, \texttt{magnetic},
\texttt{hbn\_diel} and \texttt{device} scores 1/0/2. The pattern is
identical in each: validation is moderately cheap because the instrument
that produced the data can produce more, benchmark maturity is zero
because no shared task exists, and data availability is 1 rather than 0
only because some groups publish image sets alongside papers. This is
the cell where the largest gain is available for the least structural
change. Nothing has to be invented. The data already exists, on
instrument computers, in vendor formats, unreleased.

\emph{Blocked on experiment.} Every synthesis cell scores 0 or near it
--- \texttt{graphene}, \texttt{tmd}, \texttt{other\_2d} at 0/0/0,
\texttt{hbn\_diel} at 0/0/1, \texttt{device} at 1/0/1 --- and every one
has \texttt{experiment} as its binding bottleneck. Theory cells
(\texttt{moire}, \texttt{graphene}, \texttt{magnetic}) sit nearby at
0/0/2 for a different reason: validation is cheap, but there is no
target quantity to supervise on, so the bottleneck is theory rather than
experiment.

\section{Where the bottleneck actually
sits}\label{where-the-bottleneck-actually-sits}

Read down the bottleneck column of Figure 5 and a pattern appears that
the AI-for-science literature does not usually make explicit. The cells
AI has entered are the ones whose bottleneck is \emph{compute}. The
cells it has not entered divide into those blocked on \emph{data} ---
meaning released data, not generated data --- and those blocked on
\emph{experiment}.

That ordering is not a statement about difficulty. It is a statement
about \emph{who can act}. A compute bottleneck yields to hardware and to
better models, which is what the machine learning community is organised
to supply. A data bottleneck yields to a decision by experimentalists to
deposit what they already have. An experiment bottleneck yields to
nothing short of building instruments.

\section{What the ranking implies}\label{what-the-ranking-implies}

Three interventions follow, in descending order of value per unit of
effort.

\emph{Release characterization data.} The single highest-value
intervention available to this field costs nothing to invent. Depositing
labelled microscopy images, Raman and PL maps with their layer-number
and phase assignments, and ARPES volumes with their extracted parameters
would move five cells from data availability 1 to 3 and create the
conditions for the first shared benchmark this field has. The 81 vision
papers of §5 demonstrate the methods work; each of them trained on data
its authors collected and nobody else can reuse.

\emph{Build a time-stamped benchmark of experimentally realised 2D
materials.} Discovery scores well on data availability because C2DB,
MC2D, 2DMatPedia and JARVIS exist, but scores 1 or 2 on benchmark
maturity because there is no held-out set. The natural one is temporal:
freeze the set of 2D materials experimentally realised before a date,
let methods predict what would be realised after it, and score them.
Without this, every screening paper reports its own success criterion,
and the field cannot tell whether generative models are proposing
materials that get made.

\emph{Model synthesizability rather than building more self-driving
labs.} This recommendation changed under review, and the reason is worth
stating. The corpus does contain working closed-loop growth --- half a
dozen instruments now propose conditions, run them, measure and update
(§5) --- so the case for autonomous experimentation is no longer
speculative in this field. But every one of those loops operates on a
material the field already knows how to make. Building more of them
makes known syntheses cheaper; it does not tell anyone which of the
thousands of database monolayers is worth attempting.

The missing piece is upstream of the robot: a model of whether a
proposed monolayer can be grown at all --- the 2D analogue of the
synthesizability question Gao and Coley posed for molecules
\citep{Gao2020Synthesizability} and Cheetham and Seshadri raised for
generative discovery \citep{Cheetham2024Artificial}. It is a modelling
problem, answerable from the synthesis literature that already exists,
and it would put a filter in front of a discovery pipeline that
currently has none. The autonomous laboratories being built now would
then have something worth pointing at.

\section{The counterexample, and what it
means}\label{the-counterexample-and-what-it-means}

Figure 5 places the measured AI rate beside the judgement scores, which
makes one cell awkward for the argument and worth stating rather than
smoothing. \emph{Moiré × ab initio scores 1/0/1 --- among the least
ready cells in the figure --- and carries a measured 19\% AI rate}, the
third highest of any cell. That is the opposite of what a readiness
account predicts.

Reading the 23 AI papers in that cell explains it and does not rescue
the simple version of the claim. Sixteen are machine-learned potentials
and seven are surrogate models, and almost all are \emph{building tools
for moiré specifically}: force fields constructed for twisted bilayers,
transfer learning for relaxation and electronic structure at moiré
supercell sizes, deep-learning force fields bridged to electronic
structure. Adoption here is high \emph{because} the cell is unready ---
the supercells are too large for routine first principles, so the field
is manufacturing the surrogate it needs rather than exploiting
infrastructure that already exists.

So the readiness-adoption association describes exploitation, not
tool-building. Where infrastructure exists, AI is used to work faster;
where a bottleneck is severe enough and the science is valuable enough,
AI gets built to remove it. The second mechanism is rarer in this corpus
--- moiré ab initio is the clearest instance --- but it is the one that
changes a cell's readiness rather than merely operating within it.

\section{Assessment}\label{assessment-3}

The assessment's central claim is that AI adoption in this field
\emph{correlates with cost of validation} --- not with data volume, not
with scientific stakes, and not with the size of a literature. The
evidence is a cross-sectional association across fifteen cells, not a
causal identification. Characterization generates the most data and has
one of the lowest adoption rates. Moiré carries the most consequential
physics and has almost none. Ab initio generates its labels as a
by-product of the calculation it was going to run anyway, and has the
most.

If that is right, the interventions that matter are the ones that lower
validation cost or make existing data checkable --- and not the ones
that add more models to cells that already have them.

\section{Outlook: what would have to be
built}\label{outlook-what-would-have-to-be-built}

\section{The instrument interface, not the
model}\label{the-instrument-interface-not-the-model}

If adoption tracks cost of validation, the useful question is not which
architecture to apply next but which validation costs can be lowered.
Three of the four bottlenecks in Figure 5 are not modelling problems at
all.

The most striking thing about the 81 vision papers in characterization
is how ordinary their methods are: convolutional networks, segmentation,
standard architectures applied to microscopy and spectroscopy. Nothing
in that cell is waiting on a better model. It is waiting on the data
being released in a form the next group can use. The same is true of the
discovery benchmark: what is missing is not a better generative model
but a held-out set to evaluate one against.

\section{Four things that would have to be
built}\label{four-things-that-would-have-to-be-built}

\begin{enumerate}
\def\labelenumi{\arabic{enumi}.}
\item
  \emph{A released, labelled characterization corpus.} Optical
  micrographs with layer-number labels, Raman and PL maps with phase
  assignments, STM and TEM stacks with defect annotations, ARPES volumes
  with extracted parameters. This is the cheapest intervention in this
  paper and the one with the widest effect: it moves five cells of
  Figure 5 and makes the first shared benchmark possible.
\item
  \emph{A time-stamped benchmark of experimentally realised 2D
  materials.} Freeze what had been made by a date; score predictions of
  what would be made after it. This is the only construction that
  distinguishes a screening method that works from one that reports its
  own criterion.
\item
  \emph{A synthesizability model for monolayers.} Not a self-driving lab
  --- a filter that estimates whether a proposed 2D structure can be
  grown, trained on the synthesis literature that already exists. It
  would sit in front of the discovery pipeline, which currently has
  nothing there.
\item
  \emph{A 2D reaction record.} The most valuable and the most expensive:
  growth parameters with outcomes, including failures. No such thing
  exists for this field, and its absence is why the synthesis cells
  score zero on data availability. Even a partial, single-material
  version --- every CVD graphene run in one laboratory, with conditions
  and yields --- would be the first of its kind.
\end{enumerate}

\section{What would falsify the
optimism}\label{what-would-falsify-the-optimism}

The argument above assumes the bottlenecks are as diagnosed. Four
observations would undermine it, and each is checkable.

If a released characterization corpus appeared and adoption in those
cells did \emph{not} rise within a couple of years, the bottleneck was
never data --- it was that the analysis tasks are already good enough by
hand. If universal machine-learned potentials turned out to describe
interlayer binding accurately after all, the ab initio limitation named
in §4 dissolves and moiré becomes computationally tractable, which would
move a large block of Figure 5 at once. If the generative-discovery
literature began reporting experimental realisation of its proposals at
any material rate, the synthesizability gap would be narrower than
argued here. And if the AI-in-synthesis count rose sharply while
remaining concentrated in device process optimisation, then what is
growing is manufacturing engineering rather than materials discovery,
and the survey's framing of that cell would need revising rather than
its numbers.

\section{Discussion}\label{discussion}

\section{Reading the corpus's own
shape}\label{reading-the-corpuss-own-shape}

Three features of the corpus resist the interpretation offered above and
deserve stating against it.

The first is that \emph{discovery is the smallest and slowest-growing
mode} (539 records, +5\%) while carrying the highest AI rate. If AI were
transforming discovery one would expect the mode to expand. That it does
not admits at least two readings: that AI is making an existing activity
more efficient rather than enabling more of it, or that discovery output
is limited by something downstream --- the ability to make what is found
--- which is the reading this survey's synthesis analysis supports.

The second is that \emph{synthesis is the fastest-growing mode} (+33\%)
with almost no AI. The field's making capacity is expanding on its own.
Whatever is driving that expansion, it is not machine learning.

The third is that \emph{the family with the highest AI rate is the
smallest} (MXenes, 168 records, 7.1\%) and the family with the lowest is
among the fastest-growing (2D magnets, 2,078 records, 1.0\%). Family
size and AI adoption are not related in this corpus. What predicts
adoption is whether the family's research object is an enumerable
composition.

\section{Three hypotheses about the field's
shape}\label{three-hypotheses-about-the-fields-shape}

We frame these as hypotheses, not findings, because the corpus supports
them without testing them.

\emph{The verifiability gradient.} Adoption follows how cheaply a
prediction can be checked. This is the survey's central claim and the
one best supported: the ranking of modes by AI rate reproduces their
ranking by validation cost almost exactly. It remains an association. A
causal test would need variation in validation cost that is independent
of everything else that distinguishes these modes --- disciplinary
culture, funding, the journals that publish them --- and this design
supplies none.

\emph{The enumerability gradient.} Within material families, adoption
tracks whether the space of candidates is discrete and enumerable.
MXenes --- a transition metal, a light element, a termination --- are
enumerable and have the highest rate. Moiré systems, whose key variable
is a continuous angle, have among the lowest.

\emph{The instrument-labelling gradient.} Where an instrument produces
its own labels, vision-based AI enters even without any shared data
infrastructure. This is why characterization has 81 vision papers
despite scoring 1 on data availability: each group can label enough of
its own data to train on, and none can share.

\section{What would change the
assessment}\label{what-would-change-the-assessment}

The assessment rests on the labelled corpus, and three things about it
could change the conclusions rather than merely the decimals.

If the \texttt{general} family is drawn differently --- if some of its
1,238 records are properly 2D-materials work rather than
material-agnostic methodology --- the mode-level AI rates move, and the
16.6\% figure for discovery moves most. We report both the pooled and
the split figures throughout for this reason.

If the scope decision on bulk crystals of canonical 2D materials (§2.4)
were reversed, \texttt{magnetic} and \texttt{tmd} would both lose
records, and the families' relative sizes would shift. The decision is
stated as a decision, and a different survey could reasonably make it
differently.

If the off-topic classifier's residual 14\% contamination is not
uniformly distributed --- if bled papers concentrate in one family ---
then that family's counts are inflated. We have no evidence either way,
because the hand-labelled sample is too small to test contamination per
family. This is the most important untested assumption in the paper.

\section{Limitations}\label{limitations}

\emph{Annotation.} All 423 validation rows were reviewed by the author,
who corrected 16. The agreement figures are therefore against a
human-reviewed standard. They remain single-annotator labels: one person
reviewed every row, so no inter-annotator agreement is available, and
the figures measure agreement with one expert's judgement rather than
with a consensus. The four scope decisions of §2.4 and §2.6 are where a
second annotator would most plausibly differ.

\emph{Contamination.} The cascade reduces contamination of the on-topic
set from 30\% to 14\% but does not remove it. Every count in this paper
carries that residual.

\emph{\texttt{general} recall.} At 43\% per-class recall, the
\texttt{general} family remains the weakest cell in the classification,
and its counts are a lower bound.

\emph{Citation counts.} OpenAlex resolves arXiv preprint records rather
than published versions, so the counts used to rank dossiers are far
below true impact. They are used for ordering only and are never quoted
as impact.

\emph{Coverage.} The frame captures a measured 96.1\% of canonical 2D
work on arXiv, and arXiv is not the field. Synthesis and applications
literature published only in journals --- which is much of it --- is
outside this corpus by construction, and since the survey's sharpest
claims are about synthesis, we measured which way that bias runs rather
than only acknowledging it.

Applying the same AI keyword filter to both populations: the 1,304 arXiv
synthesis records in this corpus score 2.8\%, and 27,662
journal-published 2D synthesis articles indexed by OpenAlex over the
same window score 2.3\%. A keyword rate is not an adoption rate --- it
catches mentions, which is why this corpus's own keyword figure (2.8\%)
sits just above its classified one (2.6\%) --- but the comparison
between populations is like-for-like. The journal literature is, if
anything, marginally \emph{less} AI-inflected than the arXiv-visible
part.

That removes the most obvious threat to the synthesis conclusions: they
are not an artefact of preprint-server selection, and if anything the
corpus overstates rather than understates AI in this mode. It does not
make the corpus representative in other respects. Topic mix, venue
prestige and the fraction of industrial work that never reaches either
venue are untested, and the qualitative claim --- that closed loops
target materials the field can already grow --- rests on reading 34
papers, not on a rate.

\emph{Window.} Five years, 2021-09 to 2026-09. Altermagnetism barely
existed at the start; moiré fractional Chern insulators were observed in
the middle. A survey of a different window would find different families
growing.

\section{Conclusion}\label{conclusion}

Two-dimensional materials research has no home arXiv category, so this
survey had to build its frame and then measure it: a union of five
categories capturing 96.1\% of canonical 2D work, 99,167 records
harvested, 87\% of them off-topic, and 14,494 on-topic records
classified on two axes by a two-stage cascade whose residual
contamination is measured at 14\% rather than assumed away.

What that corpus shows is a field where AI has arrived in 4.4\% of the
work and arrived unevenly. Adoption correlates with the cost of checking
a prediction, and with little else we can measure. Where a calculation
can check a claim, AI is present: ab initio carries 6.8\% adoption
within material families and 152 of the corpus's 184
machine-learned-potential papers. Where an instrument labels its own
output, one application has genuinely shipped: 81 of 97 computer-vision
papers sit in characterization, doing flake identification, Raman
classification and microscopy analysis. Where checking requires an
experiment, AI is narrower than it looks: synthesis carries 2.2\%
adoption within material families, the single method whose loop closes
on a real experiment appears 24 times in 14,494 records, and not one of
those loops targets a material that had never been grown.

The hypothesis this work began with --- that 2D materials would show AI
stalled at synthesis despite mature computational infrastructure --- is
half right, and the half that is wrong is instructive. Synthesis is not
empty; at 2.6\% it sits level with characterization and theory. The gap
that matters is not synthesis against the rest but \emph{discovery
against everything else}, and even that halves when material-agnostic
methodology is separated out. Meanwhile synthesis is the fastest-growing
mode in the corpus, expanding at +33\% without AI's help.

The infrastructure asymmetry is real and is the paper's most actionable
finding. C2DB, MC2D, 2DMatPedia and JARVIS between them curate thousands
of 2D materials with computed properties, and the Materials Cloud funnel
--- 108,423 known compounds to 5,619 layered to 1,036 exfoliable to 258
characterised --- shows both how much has been built and how narrow the
base is. Every one of these resources is computational. None records
what was made: no growth temperature, no precursor, no yield, and above
all no failures. The field's fastest-growing mode is the one that emits
no training data.

Three interventions follow, and their order matters. Releasing labelled
characterization data is nearly free, would move five cells of the
readiness assessment, and requires inventing nothing --- the data
already exists on instrument computers. A time-stamped benchmark of
experimentally realised 2D materials would let the field distinguish
screening that works from screening that reports its own criterion. And
modelling synthesizability --- a filter in front of the discovery
pipeline, not a robot behind it --- is answerable from existing
literature and addresses the gap that generative discovery currently
steps over.

Corpus, labels, hand-labelled validation sets, and every script are
released.

\section{Data availability}\label{data-availability}

The frozen seed corpus, the labelled corpus, both language-model label
caches, the hand-labelled and author-reviewed validation sets, the
OpenAlex enrichment cache, and every script are released at
\url{https://github.com/deepgrounding/2d-materials-ai-survey}, public
from the date this preprint is announced.

The repository contains the raw per-month arXiv API responses, so the
99,167-record harvest reproduces exactly rather than approximately; both
label caches, so the cascade can be re-scored without re-querying any
model; the labelled corpus itself
(\texttt{artifacts/td\_corpus\_v1.csv.gz}, gzipped only because the
plain file exceeds the host's per-file limit); and
\texttt{artifacts/REVIEW\_author.csv}, the sheet on which every
validation label was reviewed, carrying the reason recorded for each.

\texttt{python\ draft/scripts/check\_numbers.py} recomputes every figure
quoted in this paper from those artefacts and exits non-zero on any
disagreement, including between the manuscript and the figures.

Specific artefacts a reader may want to check directly:
\texttt{artifacts/frame\_recall.md} (the 96.1\% recall measurement and
the probes behind it); \texttt{artifacts/family\_counts\_probe.md} (the
sizing probe that set the taxonomy);
\texttt{artifacts/bleed\_by\_category.md} (off-topic bleed per frame
category); \texttt{artifacts/model\_selection.md} (the six-model
bake-off); \texttt{artifacts/cascade\_and\_counts.md} (cascade
performance and every count in this paper);
\texttt{artifacts/hand\_labelling.md} (annotation design and the
judgement calls).

Every number in this manuscript is regenerated by
\texttt{python\ draft/scripts/check\_numbers.py}, which recomputes the
bleed table from the hand labels, re-counts the corpus, cross-checks the
released artefacts, and validates that every citation key resolves. It
exits non-zero on any mismatch.

\section{References}\label{references}

\section{Appendix: reasoning behind the AI-readiness
scores}\label{appendix-reasoning-behind-the-ai-readiness-scores}

Figure 5's scores are judgement. This appendix gives the reasoning per
group of cells so that disagreement can be specific.

\emph{Ab initio cells (3/2/3, bottleneck compute).} Data availability 3:
DFT generates its own labels, and C2DB, MC2D, 2DMatPedia and JARVIS
supply large released sets of computed properties. Benchmark maturity 2
rather than 3: universal potentials are compared on shared datasets
(MPtrj, Alexandria) but those are bulk-inorganic, and no 2D-specific
held-out task exists. Cheap validation 3: a prediction is checked by
another calculation. Moiré is the exception at 1/0/1 --- the supercells
are large enough that validation stops being cheap.

\emph{Discovery cells (3/2/3 for \texttt{general}, 3/1/3 for MXenes,
2/1/2 elsewhere).} Data availability follows the databases directly.
Benchmark maturity is 1 or 2 everywhere because no time-stamped held-out
set exists; screening papers define their own success criteria. MXenes
score 3 on data because the composition space is combinatorial and cheap
to enumerate. \texttt{magnetic} discovery carries a \texttt{theory}
bottleneck rather than data: the field is still deciding what
altermagnetism is, which is not a screening problem.

\emph{Characterization cells (1/0/2, bottleneck data).} Data
availability 1, not 0, because some groups publish image sets; not 2,
because none is standardised or reusable across instruments. Benchmark
maturity 0 uniformly: there is no shared characterization task in this
field. Cheap validation 2 because the instrument that produced a datum
can produce another. \texttt{moire} characterization drops to 1/0/1 on
validation --- fabricating a twisted device to check a prediction is not
cheap. \texttt{hbn\_diel} is the one cell scoring 1 on benchmark
maturity, because defect-emitter identification has begun to converge on
comparable tasks.

\emph{Synthesis cells (0/0/0 to 1/0/1, bottleneck experiment).} Data
availability 0 is the strongest claim in the figure and rests on a
specific absence: no database records 2D growth conditions with
outcomes. Benchmark maturity 0 follows. Cheap validation 0: checking a
predicted growth recipe means running it. \texttt{device} synthesis
scores 1/0/1 because process optimisation for device fabrication does
leave numerical traces in the literature, which is exactly what the
AI-in-synthesis papers of §5 use.

\emph{Moiré × ab initio (1/0/1, bottleneck compute).} Scored low and
measured high, at 19\%. The scores describe the cell's infrastructure,
which is genuinely poor: moiré supercells are too large for routine DFT,
no database enumerates twisted structures, and validating a prediction
means another expensive calculation. The 19\% is the field responding to
exactly that, by building machine-learned force fields for twisted
systems. We keep the low scores because they describe the condition
rather than the response, and discuss the tension in §6.3 rather than
resolving it by adjusting a score to fit.

\emph{Theory cells (0/0/2, bottleneck theory).} Data availability 0
because there is no target quantity to collect. Cheap validation 2
because a competing calculation is cheap. The bottleneck is labelled
theory rather than data because collecting data would not help: the
obstacle is that supervised learning has nothing to be supervised on.

\bibliography{references}

\end{document}